\documentclass[12pt]{article}
\usepackage{amsmath}
\usepackage{prodint}
\usepackage{graphicx}
\usepackage{enumerate}
\usepackage{natbib}
\usepackage{url} %
\usepackage{binomexp}
\usepackage{mathtools}
\usepackage{amsfonts}
\usepackage{mathrsfs}
\RequirePackage{subcaption}
\usepackage{booktabs}
\usepackage{bbm}
\usepackage{dsfont}
\usepackage{longtable}
\usepackage{tabulary}
\usepackage{yhmath}
\usepackage{bm}
\usepackage{amssymb}
\usepackage[nodisplayskipstretch]{setspace}
\usepackage{tikz}
\usetikzlibrary{arrows.meta, decorations.pathmorphing, decorations.pathreplacing, positioning, calc, shadows.blur}
\usepackage{float}
\usepackage{color}
\usepackage{stmaryrd}
\usepackage{paralist}
\usepackage{multirow}
\usepackage{threeparttable}
\usepackage{soul}
\usepackage{algorithm,algpseudocode}
\makeatletter
\newcommand{\algmargin}{\the\ALG@thistlm}
\makeatother
\newlength{\whilewidth}
\algdef{SE}[parWHILE]{parWhile}{EndparWhile}[1]
  {\parbox[t]{\dimexpr\linewidth-\algmargin}{%
     \hangindent\whilewidth\strut\algorithmicwhile\ #1\ \algorithmicdo\strut}}{\algorithmicend\ \algorithmicwhile}%
\algnewcommand{\parState}[1]{\State%
  \parbox[t]{\dimexpr\linewidth-\algmargin}{\strut #1\strut}}

\DeclareMathOperator*{\argmin}{argmin}

\newcommand{\bfa}{\bm{a}}

\newcommand{\bfc}{\bm{c}}

\newcommand{\bfs}{\bm{s}}

\newcommand{\bfw}{\bm{w}}
\newcommand{\bfx}{\bm{x}}

\newcommand{\rmd}{\mathrm{d}}

\newcommand{\bfA}{\bm{A}}

\newcommand{\bfC}{\bm{C}}

\newcommand{\bfO}{\bm{O}}

\newcommand{\bfS}{\bm{S}}

\newcommand{\bfW}{\bm{W}}
\newcommand{\bfX}{\bm{X}}

\newcommand{\bfZ}{\bm{Z}}

\newcommand{\bbB}{\mathbb{B}}

\newcommand{\bbE}{\mathbb{E}}
\newcommand{\bbG}{\mathbb{G}}

\newcommand{\bbP}{\mathbb{P}}

\newcommand{\bbR}{\mathbb{R}}

\newcommand{\bbZ}{\mathbb{Z}}

\newcommand{\bbone}{\mathbbm{1}}

\newcommand{\calA}{\mathcal{A}}

\newcommand{\calC}{\mathcal{C}}
\newcommand{\calD}{\mathcal{D}}

\newcommand{\calH}{\mathcal{H}}
\newcommand{\calI}{\mathcal{I}}

\newcommand{\calL}{\mathcal{L}}

\newcommand{\calN}{\mathcal{N}}
\newcommand{\calO}{\mathcal{O}}
\newcommand{\calP}{\mathcal{P}}
\newcommand{\calQ}{\mathcal{Q}}
\newcommand{\calR}{\mathcal{R}}
\newcommand{\calS}{\mathcal{S}}

\newcommand{\calV}{\mathcal{V}}
\newcommand{\calW}{\mathcal{W}}
\newcommand{\calX}{\mathcal{X}}
\newcommand{\calY}{\mathcal{Y}}
\newcommand{\calZ}{\mathcal{Z}}

\usepackage[colorlinks=true,linkcolor=blue,citecolor=black]{hyperref}
\newtheorem{theorem}{Theorem}
\newtheorem{assumption}{Assumption}
\newtheorem{proposition}{Proposition}
\newtheorem{corollary}{Corollary}
\newtheorem{lemma}{Lemma}

\newtheorem{example}{Example}
\makeatletter
    {\@begintheorem{Example}{\ref{#1} (Continued)}}%
    {\@endtheorem}
\makeatother
\newtheorem{definition}{Definition}

\newcommand{\blind}{0}

\allowdisplaybreaks

\usetikzlibrary{shapes,decorations,arrows,calc,arrows.meta,fit,positioning}
\tikzset{
     -Latex,auto,node distance =1 cm and 1 cm,semithick,
     state/.style ={ellipse, draw, minimum width = 0.7 cm},
     point/.style = {circle, draw, inner sep=0.04cm,fill,node contents={}},
    bidirected/.style={Latex-Latex,dashed},
     el/.style = {inner sep=2pt, align=left, sloped}
 }

\begin{document}

\def\spacingset#1{\renewcommand{\baselinestretch}%
{#1}\small\normalsize} \spacingset{1}

\if0\blind
{
  \begin{center}
	{\Large \bf Doubly robust inference for the quantile treatment effect under unmeasured confounding}\\[0.5cm]
	{\large Xiangnan Feng$^1$ ~ Zhongyi Zhu$^1$ ~ Xinyuan Chen$^{2,\ast}$}\\[0.2cm]
	$^1$Department of Statistics and Data Science, School of Management, Fudan University, \\ Shanghai, Shanghai, China\\
	$^2$Department of Mathematics and Statistics, Mississippi State University, \\Mississippi State, MS, USA\\
	$^\ast$xchen@math.msstate.edu
  \end{center}
} \fi

\if1\blind
{
  \bigskip
  \bigskip
  \bigskip
  \begin{center}
    {\Large \bf Doubly robust inference for the quantile treatment effect under unmeasured confounding}
\end{center}
  \medskip
} \fi

\begin{abstract}
    We study estimation and inference for the quantile treatment effect under unmeasured confounding. The identification is through a conditional moment restriction, which covers the nonparametric instrumental variable and proximal causal inference settings. The primary nuisance solves an ill-posed inverse problem indexed by the outcome threshold and need not be unique. Without completeness, a source condition point identifies the counterfactual distribution function through a minimum-norm dual nuisance. Our proposed doubly robust estimator solves a Neyman orthogonal estimating equation in which the primary nuisance is fitted at a preliminary quantile estimate obtained by three-way cross-fitting. The bias of the estimating equation is bilinear in the two nuisance errors at any such evaluation point. The estimator is therefore consistent if the limiting dual nuisance solves the adjoint equation. If the primary nuisance is correct, a misspecified dual nuisance only introduces bias at second order. Intervals and uniform bands are obtained through inverting the estimating equation and need no estimate of the counterfactual density. We establish $\sqrt n$ weak convergence of the quantile process and asymptotically exact coverage of the intervals and bands for each counterfactual quantile.
\end{abstract}

\noindent%

\spacingset{1.75} %

\section{Introduction} \label{sec:intro}

Estimating the quantile treatment effect (QTE) is of broad interest in causal inference, since it describes how a treatment affects different areas of the potential outcome distribution. Much of that interest comes from economics and the social sciences, where the typical estimand is the \emph{unconditional} QTE, a contrast of marginal counterfactual quantiles, since policy questions concern the marginal distribution \citep[e.g.,][]{Frolich2013, Powell2020}, for example, the lower tails of the wage or birth-weight distribution. These studies mostly rely on observational data. Unmeasured confounding between the potential outcomes and the treatment, for instance through unobserved individual heterogeneity, is then common, and it violates conditional ignorability \citep[e.g.,][]{Firpo2007}. Recent work under ignorability has brought debiased machine learning \citep[DML,][]{Chernozhukov2018} into QTE estimation, with multiply robust and efficient estimators built from an outcome regression and a propensity score \citep{Kallus2024, Cheng2025, Cheng2026}.

Under unmeasured confounding, covariate adjustment alone no longer identifies the marginal counterfactual distribution function. Identification then relies on a primary nuisance function that solves a conditional moment restriction (CMR). Two examples are the conditional distribution function of the potential outcome in the nonparametric instrumental variable (NPIV) setting \citep[e.g.,][]{Newey2003} and the outcome bridge function in the proximal causal inference (PCI) setting \citep[e.g.,][]{Cui2024}. Solving the CMR is an ill-posed inverse problem \citep{Carrasco2007}, and its solution is not unique when the completeness condition fails. For quantiles, a further difficulty is that the primary nuisance is indexed by the threshold, so uniform results require control of the whole \emph{trajectory} over all thresholds.

In this article, we develop doubly robust estimation and inference for the unconditional QTE under unmeasured confounding without completeness. We obtain the marginal quantile by inverting the marginal distribution function. That distribution function is point identified under the source condition of the inverse problem literature \citep[e.g.,][]{Engl1996, Carrasco2007, Darolles2011}, which requires the Riesz representer to lie in the range of a self-adjoint operator. The same condition, called \emph{strong identification} by \citet{Bennett2025}, identifies a minimum-norm dual nuisance. The marginal distribution function is then the inner product of that dual nuisance with any solution of the CMR. A second source condition, on the minimum-norm primary nuisance, makes its trajectory uniformly H\"older continuous, which the proofs require since the primary nuisance is evaluated at a random evaluation point.

We build the estimator from a Neyman orthogonal score of the marginal quantile. Its population bias is a bilinear form in the errors of the two nuisance functions. The primary nuisance, however, is indexed by the quantile to be estimated. We therefore fit it at a preliminary quantile estimate computed on a separate part of the sample through the three-way split of \citet{Kallus2024}, instead of at every candidate threshold. We call that evaluation point the \emph{anchor}. The bilinear form of the bias holds at an \emph{arbitrary} anchor. Two consequences follow. The estimator is consistent as long as the limit of the dual nuisance solves the adjoint equation, regardless of the primary nuisance and the anchor. And when the primary nuisance is correct, and the anchor inherits the error of the dual nuisance, that error enters the estimator only at second order. We smooth the indicator as in \citet{He2023}, which makes the estimating equation continuous in the threshold. Intervals and uniform bands are obtained by inverting the estimating equation, so they need no estimate of the counterfactual density, and a multiplier bootstrap \citep{Belloni2018} gives the critical value of the bands. 
We implement the nuisance estimators with the minimax estimators of \citet{Bennett2025}.
We establish pointwise and uniform consistency and $\sqrt n$-rate weak convergence of the quantile process, and asymptotically exact coverage of the intervals and bands for each counterfactual quantile.

The literature on QTE estimation under unmeasured confounding falls roughly into four groups. The first identifies a \emph{local} QTE for compliers under instrument monotonicity. \citet{Frolich2013} give a semiparametrically efficient estimator, and related work covers censoring, mediation, and machine learning \citep[e.g.,][]{Melly2016, Wei2021, Hsu2022, Hsu2023doubly}. The second replaces monotonicity with rank similarity and identifies the structural quantile function \citep{Chernozhukov2005}, from which the unconditional QTE follows by integration \citep[e.g.,][]{Chernozhukov2006, Chernozhukov2008, Wuthrich2019, Wuthrich2020, Powell2020, Jin2025}. The third relaxes rank similarity with richer instruments, at the cost of partial identification \citep[e.g.,][]{Han2025quantile}. The fourth, closest to this article, treats the identifying restriction as an ill-posed inverse problem under completeness \citep[e.g.,][]{Newey2003, Chernozhukov2007, Horowitz2007, Gagliardini2012, ChenPouzo2012}. Separately, the PCI literature replaces instruments with confounding proxies, and its identification and estimation theory is developed mainly for \emph{mean} functionals \citep[e.g.,][]{Miao2018, Tchetgen2024, Cui2024, Miao2024, Kallus2021, Singh2020}. Only \citet{WangICLR2027} studies the proximal counterfactual distribution and quantile processes. Their approach focuses on the binary treatment and cannot handle the NPIV setting.

The rest of the article is organized as follows. \S\ref{sec:setup} gives the setup and identification, \S\ref{sec:estimation} the estimator, \S\ref{sec:asymptotic} its asymptotic properties, \S\ref{sec:simulation} a simulation study, and \S\ref{sec:application} a data application. \S\ref{sec:conclusion} concludes.

\section{Problem setup and identification} \label{sec:setup}

\subsection{Setup and estimand} \label{subsec:setup}

Let $\bfO_1,\ldots,\bfO_n$ be independent and identically distributed (i.i.d.) observations taking values in $\calO$. All sample spaces in this article are standard Borel. Each $\bfO_i$ contains a treatment $\bfA_i\in\calA$, and the treatment space $\calA$ is otherwise arbitrary. Let $\calA_0\subseteq\calA$, with $|\calA_0|\geq2$, be the finite set of treatment levels at which the marginal quantile is evaluated. For each $\bfa\in\calA$, let $Y_i(\bfa)\in\calY\subseteq\bbR$ be the potential outcome \citep{Rubin1974}. Under the stable unit treatment value assumption, the observed outcome $Y_i\equiv Y_i(\bfA_i)$ is part of $\bfO_i$. The target parameter is the counterfactual marginal quantile
\begin{align} \label{eq:estimand}
    Q_{\bfa}^\star(\tau) \equiv \inf\left\{ y : F_{\bfa}^\star(y) \geq \tau \right\}, \quad \tau \in (0,1),
\end{align}
where $F_{\bfa}^\star(y) \equiv \bbP\{Y_i(\bfa) \leq y\}$. A star marks the true value of a quantity, as distinct from a generic argument. The QTE is $\Delta Q_{\bfa,\bfa'}(\tau)\equiv Q_{\bfa}^\star(\tau) - Q_{\bfa'}^\star(\tau)$ for $\bfa\neq \bfa'$ in $\calA_0$, and its estimator follows from that of $Q_{\bfa}^\star(\tau)$. Let $\bfX_i \in \calX \subseteq \bbR^{d_X}$ denote the covariates. Confounding is unmeasured in the sense that $Y_i(\bfa)\not\perp\bfA_i|\bfX_i$.

Two further groups of observed variables carry the identifying information. Let $\calS$ and $\calC$ denote the structural and instrumental domains, respectively. Then, $\bfS_i \in \calS \subseteq \bbR^{d_S}$ contains the variables on which the primary nuisance is defined, and $\bfC_i \in \calC \subseteq \bbR^{d_C}$ contains the variables on which the CMR is imposed. Confounding remains unmeasured given the structural variables, $Y_i(\bfa)\not\perp\bfA_i|\bfS_i$. The instrumental variables may or may not contain the treatment.

\subsection{The identifying inverse problem}  \label{subsec:inverse-problem}

The observed data identify $\bbP\{Y_i(\bfa)\leq y|\bfA_i=\bfa\}$, the potential outcome distribution among units that received $\bfa$, but not $F_{\bfa}^\star(y)$. Following the formulation of CMRs as linear inverse problems \citep[e.g.,][]{Newey2003, Carrasco2007, Darolles2011}, we cast the identification of $F_{\bfa}^\star(y)$ as a linear inverse problem for a primary nuisance indexed by $y \in \calY$. Let $\calH = \calL_2(\calA \times \calS)$ be the ambient primary space with $\langle g, h \rangle_{\calH} = \bbE\{g(\bfA,\bfS)h(\bfA,\bfS)\}$. Define the conditional expectation operator $\calP:\calH \to \calL_2(\calC)$ and its adjoint $\calP^*: \calL_2(\calC) \to \calH$ by
\begin{align} \label{eq:operators}
    \calP[h](\bfC) = \bbE\{h(\bfA,\bfS)|\bfC\}
    \quad\text{and}\quad
    \calP^*[q](\bfA, \bfS) = \bbE\{q(\bfC)|\bfA, \bfS\}.
\end{align}
Both operators are bounded, with $\|\calP[h]\|_{\calL_2}\leq\|h\|_{\calH}$ and $\|\calP^*[q]\|_{\calH}\leq\|q\|_{\calL_2}$ by Jensen's inequality. \S\ref{S-sec:supp-identification-remarks} of the Supplementary Material explains why $\calH$ is the full space $\calL_2(\calA\times\calS)$ rather than a subspace.

Let $r^\star(y,\bfC) = \bbE\{\bbone(Y \leq y)|\bfC\}$. For a fixed threshold $y$, the target primary nuisance $h^\star(y)\in\calH$ solves the CMR
\begin{align} \label{eq:general-CMR}
    \calP[h^\star(y)](\bfC) = r^\star(y,\bfC).
\end{align}
As $y$ varies, $y \mapsto h^\star(y)$ traces a trajectory in $\calH$. The operator $\calP$ may have a nontrivial null space, in which case \eqref{eq:general-CMR} has the affine solution set $\calH_0(y) = \{h \in \calH : \calP[h](\bfC) = r^\star(y, \bfC) \text{ a.s.}\}$, whose elements are $h^\star(y) + \Delta h(y)$ with $\Delta h(y) \in \mathrm{null}(\calP)$. Minimizing an empirical analog of \eqref{eq:general-CMR} then yields an arbitrary element of $\calH_0(y)$, so the primary nuisance is set identified. Because $\mathrm{null}(\calP)$ is closed, $\calH_0(y)$ is a closed affine set with a unique element of minimal norm, $h^\dagger(y) \equiv \argmin_{h \in \calH_0(y)} \|h\|_{\calH}$, which is the orthogonal projection of any element of $\calH_0(y)$ onto $\mathrm{null}(\calP)^\perp$. We consider the following two specific examples.

\begin{example} \label{ex:npiv}
    In the NPIV setting \citep[e.g.,][]{Newey2003}, let $\bfZ\in\calZ\subset\bbR^{d_Z}$ denote the instruments and $\bfO=(Y,\bfA,\bfX,\bfZ)$. The primary nuisance is $h(y,\bfa,\bfx) = F_{\bfa}(y|\bfx)$, the conditional distribution function of $Y(\bfa)$ given $\bfX=\bfx$, and \eqref{eq:general-CMR} becomes $\bbE \{F_{\bfA}(y|\bfX)| \bfX, \bfZ \} = \bbE \{ \bbone( Y \leq y ) | \bfX, \bfZ \}$, with $\bfS = \bfX$ and $\bfC = (\bfX, \bfZ)$. The operator $\calP$ averages $h$ over the conditional law of $\bfA$ given $(\bfX,\bfZ)$. Without completeness, distinct functions can share the same average, and $F_{\bfa}(y|\bfx)$ is one element of $\calH_0(y)$, not necessarily $h^\dagger(y)$.
\end{example}

\begin{example} \label{ex:pci}
    In the PCI setting \citep[e.g.,][]{Cui2024}, let $\bfZ$ and $\bfW\in\calW\subset\bbR^{d_W}$ denote the treatment and outcome proxies and $\bfO = (Y,\bfA,\bfX,\bfZ,\bfW)$. The primary nuisance is the outcome bridge function $h(y,\bfa,\bfx,\bfw)$, and \eqref{eq:general-CMR} becomes $\bbE \{h(y,\bfA,\bfX,\bfW)| \bfA,\bfX,\bfZ \} = \bbE \{ \bbone( Y \leq y ) | \bfA,\bfX,\bfZ \}$, with $\bfS = (\bfX,\bfW)$ and $\bfC = (\bfA,\bfX,\bfZ)$. Two functions of $\bfW$ that agree after conditioning on the unmeasured confounder are indistinguishable, so $\calH_0(y)$ is again not a singleton in general. Unlike Example \ref{ex:npiv}, the bridge function need not be increasing in $y$ or bounded in $[0,1]$.
\end{example}

\subsection{Point identification of the target parameter} \label{subsec:point-identification}

Although the primary nuisance is only set identified, the marginal distribution function $F_{\bfa}^\star(y)$ can still be point identified, following the argument of \citet{Bennett2025} for mean functionals. For $\bfa\in\calA_0$, $F_{\bfa}^\star(y)$ is the linear functional $\theta_{\bfa}\{h^\star(y)\}\equiv\bbE\{h^\star(y,\bfa,\bfS)\}$ of the primary nuisance, obtained by fixing the treatment at $\bfa$ and averaging over the structural domain. The argument represents $\theta_{\bfa}$ as an inner product on $\calH$, so $\theta_{\bfa}$ must be bounded on $\calH$. This requires each level in $\calA_0$ to be received with a conditional probability bounded away from zero, which is the following overlap condition.

\begin{assumption}[Overlap] \label{asp:overlap}
    There exists a deterministic constant $\underline\kappa > 0$ such that $f_{\bfA|\bfS}(\bfa|\bfs) \equiv \bbP(\bfA = \bfa | \bfS = \bfs) \geq \underline\kappa$ for all $\bfa \in \calA_0$ and almost all $\bfs \in \calS$.
\end{assumption}

Assumption \ref{asp:overlap} makes each level in $\calA_0$ an atom of the conditional law of $\bfA$ given $\bfS$. It covers binary, multi-valued, and countably supported treatments, and treatments whose distribution mixes atoms with a continuous part, provided the levels in $\calA_0$ are atoms.
Under Assumption \ref{asp:overlap}, $\theta_{\bfa}$ is bounded, and the Riesz representation theorem gives a unique $\alpha_{\bfa} \in \calH$ with
\begin{align} \label{eq:general-riesz}
    \theta_{\bfa}\{h^\star(y)\} = \langle \alpha_{\bfa}, h^\star(y) \rangle_{\calH} = \bbE\{\alpha_{\bfa}(\bfA,\bfS) h^\star(y,\bfA,\bfS)\}.
\end{align}
\S\ref{S-sec:supp-riesz} of the Supplementary Material shows that
\begin{align} \label{eq:riesz-form}
    \alpha_{\bfa}(\bfA, \bfS) = \frac{\bbone(\bfA = \bfa)}{f_{\bfA | \bfS}(\bfa | \bfS)}
    \quad\text{and}\quad
    \|\alpha_{\bfa}\|_{\calH}^2 = \bbE\left\{\frac{1}{f_{\bfA|\bfS}(\bfa|\bfS)}\right\} \leq \underline\kappa^{-1}.
\end{align}
Note that the atom requirement cannot be dropped. Specifically, at a treatment level $\bfa$ that carries no conditional mass, $\theta_{\bfa}$ is not defined on $\calH$, and neither the representer nor the dual nuisance exists (\S\ref{S-sec:supp-identification-remarks} of the Supplementary Material).

For $F_{\bfa}^\star(y)$ to be point identified regardless of which element of $\calH_0(y)$ is selected, $\theta_{\bfa}$ must be constant on $\calH_0(y)$. By \eqref{eq:general-riesz}, we have $\theta_{\bfa}\{h^\star(y)+\Delta h(y)\} - \theta_{\bfa}\{h^\star(y)\} = \langle \alpha_{\bfa}, \Delta h(y) \rangle_{\calH}$, which vanishes for every $\Delta h(y) \in \mathrm{null}(\calP)$ when $\alpha_{\bfa} \in \mathrm{null}(\calP)^\perp$. We adopt the source condition \citep[e.g.,][]{Engl1996, Carrasco2007, Darolles2011}, also labeled strong identification in \citet{Bennett2025}, that $\alpha_{\bfa} \in \calR(\calP^*\calP)$. It is stated through the two solution sets
\begin{align*}
    \calQ_0 \equiv \left\{q \in \calL_2(\calC) : \calP^*[q] = \alpha_{\bfa}\right\}
    \quad\text{and}\quad
    \Xi_0 \equiv \left\{\xi \in \calH : \calP^*[\calP[\xi]] = \alpha_{\bfa}\right\},
\end{align*}
whose elements are the dual nuisance functions and their pre-images, respectively. When nonempty, $\calQ_0$ is a closed affine set, with a unique element of minimal norm $q_{\bfa}^\dagger \equiv \argmin_{q \in \calQ_0}\|q\|_{\calL_2}$. The source condition is stronger than point identification requires. It guarantees that a dual nuisance exists and gives the minimax programs in \S\ref{subsec:flexible} a single target (Remark \ref{S-rmk:supp-nested} in \S\ref{S-sec:supp-identification-remarks} of the Supplementary Material).

\begin{assumption}[Identification] \label{asp:general-identification}
    For all $\bfa \in \calA_0$, the following hold. (i) For all $y \in \calY$, $\calH_0(y) \neq \emptyset$. (ii) For all $y \in \calY$, $F_{\bfa}^\star(y) = \bbE\{h^\star(y, \bfa, \bfS)\}$ for some $h^\star(y) \in \calH_0(y)$. (iii) $\alpha_{\bfa} \in \calR(\calP^*\calP)$. (iv) $F_{\bfa}^\star(y)$ is strictly increasing and continuous in $y$. (v) There exists a deterministic constant $\overline M_q < \infty$ such that $\|q_{\bfa}^\dagger\|_\infty \leq \overline M_q$.
\end{assumption}

Parts (i) and (ii) link the CMR to the potential outcomes. In Example \ref{ex:npiv}, they hold if the conditional distribution functions solve the CMR. With a binary treatment, exclusion and instrument independence, this holds if and only if the effect of the treatment on $\bbone(Y\leq y)$ is the same among treated and untreated units with the same $(\bfX,\bfZ)$. This holds if the unmeasured confounder affects selection and the outcome level but does not modify the treatment effect, as in Design 1 of \S\ref{sec:simulation}, and it fails under selection on gains (\S\ref{S-sec:supp-examples} of the Supplementary Material). In Example \ref{ex:pci}, they hold at each $y$ when the proximal identification conditions of \citet{Miao2018} and \citet{Cui2024} hold with $\bbone(Y\leq y)$ as the outcome. Unlike Example \ref{ex:npiv}, Example \ref{ex:pci} places no restriction on how the unmeasured confounder $U$ modifies the treatment effect, and \citet{Tchetgen2024} discuss how to choose the proxies among measured covariates.
Part (iii) is the source condition. It makes $\calQ_0$ nonempty, and it is non-nested with completeness (\S\ref{S-subsec:supp-completeness} of the Supplementary Material). In Example \ref{ex:npiv} with a binary treatment, parts (iii) and (v) hold if the first-stage partial $R^2$ of $\bfZ$ given $\bfX$ is bounded away from zero (Lemma \ref{S-lem:supp-binary-npiv} in \S\ref{S-sec:supp-examples}). In Example \ref{ex:pci}, part (iii) requires the treatment proxies to be informative about $U$ (Example \ref{S-ex:supp-source-no-complete}). Part (iv) makes the inversion in \eqref{eq:estimand} well-posed and holds if $Y(\bfa)$ has a positive density on $\calY$. Part (v) bounds the dual nuisance, as overlap bounds inverse propensity weights, and is used throughout the asymptotic analysis.

\begin{proposition} \label{prop:identification}
    Under Assumptions \ref{asp:overlap} and \ref{asp:general-identification}, for every $y \in \calY$, $h_0(y) \in \calH_0(y)$, and $q \in \calQ_0$,
    \begin{align} \label{eq:identification}
        F_{\bfa}^\star(y) = \bbE\{h_0(y, \bfa, \bfS)\} = \bbE\{q(\bfC)\,\bbone(Y \leq y)\},
    \end{align}
    and $Q_{\bfa}^\star(\tau) = \inf\{y \in \calY : F_{\bfa}^\star(y) \geq \tau\}$ is point identified for every $\tau \in (0,1)$.
\end{proposition}

\S\ref{S-sec:supp-identification} of the Supplementary Material proves Proposition \ref{prop:identification}. The second equality in \eqref{eq:identification} holds for \emph{every} element of $\calQ_0$, not only for $q_{\bfa}^\dagger$. Hence the double robustness in \S\ref{subsec:double-robustness} only requires that the dual nuisance solve the adjoint equation. In Example \ref{ex:npiv}, $q_{\bfa}^\dagger$ is negative on a set of positive probability when every level in $\calA_0$ has positive probability given $(\bfX,\bfZ)$. In Example \ref{ex:pci}, $q_{\bfa}^\dagger$ vanishes when $\bfA\neq\bfa$, so it has no positive lower bound. It can also be negative when $\bfA=\bfa$ (Lemma \ref{S-lem:dual-sign} in \S\ref{S-sec:supp-dual} of the Supplementary Material). The estimating equations below therefore also need not be monotone in $y$.

\section{Doubly robust estimation} \label{sec:estimation}

\subsection{Neyman orthogonal score} \label{subsec:neyman}

Let $\eta \equiv (h, q_{\bfa})$ denote the collection of the primary nuisance, a map $y\mapsto h(y)$ from $\calY$ to $\calH$, and the dual nuisance $q_{\bfa}\in\calL_2(\calC)$, and let $\eta^\dagger \equiv (h^\dagger, q_{\bfa}^\dagger)$. For $y\in\calY$, define the moment function
\begin{align} \label{eq:CDF-neyman}
    \varphi_{F,\bfa}(y, \eta; \bfO) = h(y,\bfa,\bfS) - F_{\bfa}^\star(y) + q_{\bfa}(\bfC) \left\{\bbone(Y \leq y) - h(y,\bfA,\bfS)\right\}.
\end{align}
Write $f_Y$ for the density of the observed outcome, $f_{Y|\bfC}$ for the conditional density of $Y$ given $\bfC$, and $f_{\bfa}^\star$ for the density of $Y(\bfa)$. We adopt the following regularity conditions.

\begin{assumption} \label{asp:regularity-neyman}
    (i) The dimensions $d_S$ and $d_C$ are fixed, while $n \to \infty$. (ii) For all $\bfa \in \calA_0$, $f_{\bfa}^\star(y)$ is continuously differentiable and bounded away from zero on $\calY(\epsilon)$, where $\calY(\epsilon) \subset \calY$ is a compact interval whose interior contains $Q_{\bfa}^\star(\tau)$ for every $\tau \in [\epsilon, 1-\epsilon]$, with $\epsilon > 0$. (iii) There exist deterministic constants $\overline M_f, \overline M_{f|\bfC}, \overline M_{f'|\bfC} < \infty$ such that $\|f_Y\|_\infty \vee \|f_{\bfa}^\star\|_\infty \leq \overline M_f$ on $\bbR$, $f_{\bfa}^\star$ is uniformly continuous on $\bbR$, and $f_{Y|\bfC}(v|\bfc)$ is continuously differentiable in $v$ with $\sup_{v\in\bbR}\|f_{Y|\bfC}(v|\cdot)\|_\infty \leq \overline M_{f|\bfC}$ and $\sup_{v\in\bbR}\|\partial_v f_{Y|\bfC}(v|\cdot)\|_\infty \leq \overline M_{f'|\bfC}$. (iv) For all $\bfa \in \calA_0$, the map $\tau \mapsto \|\varphi_{F,\bfa}\{Q_{\bfa}^\star(\tau), \eta^\dagger; \bfO\}\|_{\calL_2}$ is continuous and bounded away from zero on $[\epsilon,1-\epsilon]$.
\end{assumption}

Part (ii) restricts the quantile levels to $[\epsilon, 1-\epsilon]$, on which the counterfactual density is bounded below. Part (iii) gives the smoothness used by the kernel smoothing below. Its two conditional-density bounds control the modulus of continuity of the trajectory $y\mapsto h^\dagger(y)$ and the $O(u_n^2)$ smoothing bias (Lemmas \ref{S-lem:trajectory-continuity} and \ref{S-lem:kernel-convergence} of the Supplementary Material).

\begin{theorem} \label{thm:neyman}
    Under Assumptions \ref{asp:overlap} and \ref{asp:general-identification}, for every $\bfa\in\calA_0$ and $y\in\calY$, the moment function \eqref{eq:CDF-neyman} is Neyman orthogonal for $F_{\bfa}^\star(y)$. That is, $\bbE\{\varphi_{F,\bfa}(y,\eta;\bfO)\}=0$ if $h(y)\in\calH_0(y)$ or $q_{\bfa}\in\calQ_0$, and the G\^ateaux derivative of $\eta\mapsto\bbE\{\varphi_{F,\bfa}(y,\eta;\bfO)\}$ vanishes in every direction at every $\eta$ with $h(y)\in\calH_0(y)$ and $q_{\bfa}\in\calQ_0$. Under Assumptions \ref{asp:overlap}--\ref{asp:regularity-neyman}, for every $\tau\in[\epsilon,1-\epsilon]$, the moment function
    \begin{align} \label{eq:QTE-neyman}
        \varphi_{Q,\bfa}(\tau, \eta; \bfO) = - \frac{\varphi_{F,\bfa}\{Q_{\bfa}^\star(\tau), \eta; \bfO\}}{f_{\bfa}^\star\{Q_{\bfa}^\star(\tau)\}}
    \end{align}
    is Neyman orthogonal for $Q_{\bfa}^\star(\tau)$ in the same sense.
\end{theorem}

\S\ref{S-sec:supp-theorem-1} of the Supplementary Material proves Theorem \ref{thm:neyman} and gives the von Mises calculation from which \eqref{eq:CDF-neyman} is derived. In Example \ref{ex:pci} with a binary treatment, suppose both conditional expectation operators are surjective, so both bridge functions are unique, and the distribution function is pathwise differentiable uniformly near $Q_{\bfa}^\star(\tau)$. Then, \eqref{eq:QTE-neyman} evaluated at $\eta^\dagger$ is the efficient influence function of $Q_{\bfa}^\star(\tau)$ (\S\ref{S-subsec:supp-efficiency} of the Supplementary Material).

For estimation, we replace $F_{\bfa}^\star(y)$ by the target level $\tau$, and we decouple the threshold at which the primary nuisance is evaluated from the threshold at which the indicator is evaluated, which gives
\begin{align} \label{eq:psi-un}
    \psi_{\bfa}^{\mathrm{un}}(\gamma, y, \tau, \eta; \bfO) = h(\gamma,\bfa,\bfS) - \tau + q_{\bfa}(\bfC) \left\{\bbone(Y \leq y) - h(\gamma,\bfA,\bfS)\right\}.
\end{align}
We call $\gamma$ the anchor. Theorem \ref{thm:mixed-bias} gives the population mean of \eqref{eq:psi-un} for every primary nuisance, dual nuisance, and anchor.

\begin{theorem} \label{thm:mixed-bias}
    Under Assumptions \ref{asp:overlap} and \ref{asp:general-identification}, for every map $h:\calY\to\calH$, $q_{\bfa} \in \calL_2(\calC)$, and $y,\gamma \in \calY$,
    \begin{align} \label{eq:master-identity}
        \bbE\left\{\psi_{\bfa}^{\mathrm{un}}(\gamma, y, \tau, \eta; \bfO)\right\} = F_{\bfa}^\star(y) - \tau + \left\langle\, q_{\bfa} - q_{\bfa}^\dagger,\; \calP\left[\,h^\dagger(y) - h(\gamma)\,\right] \right\rangle_{\calL_2},
    \end{align}
    and, for every $y_1 \leq y_2$ in $\calY$,
    \begin{align} \label{eq:master-increment}
        \bbE\left\{\psi_{\bfa}^{\mathrm{un}}(\gamma, y_2, \tau, \eta; \bfO)\right\} - \bbE\left\{\psi_{\bfa}^{\mathrm{un}}(\gamma, y_1, \tau, \eta; \bfO)\right\} = \bbE\left[q_{\bfa}(\bfC)\{F_{Y|\bfC}(y_2 | \bfC) - F_{Y|\bfC}(y_1 | \bfC)\}\right].
    \end{align}
\end{theorem}

\S\ref{S-sec:supp-dr} of the Supplementary Material proves Theorem \ref{thm:mixed-bias}. The bias in \eqref{eq:master-identity} is a bilinear form in the dual error $q_{\bfa} - q_{\bfa}^\dagger$ and the primary error $h^\dagger(y) - h(\gamma)$, and the anchor error is absorbed into the primary error. With $\gamma = y$, the bias is quadratic along any path through $\eta^\dagger$, so its first derivative vanishes and \eqref{eq:CDF-neyman} is Neyman orthogonal. This extends the mixed bias identity of \citet{Bennett2025} to the distribution function. By \eqref{eq:master-increment}, the increments of the estimating function in $y$ do not depend on the primary nuisance or the anchor. Instead, they depend on the nuisances only through the dual nuisance $q_{\bfa}$, which is controlled in Assumption \ref{asp:misspec}(ii).

\subsection{Nuisance estimation} \label{subsec:flexible}

Both nuisance functions $\eta = (h,q_{\bfa})$ are estimated on fold-specific training subsamples (specified in \S\ref{subsec:quantile-estimation}) by the empirical minimax programs of \citet{Bennett2025}. For the primary nuisance on fold $k$, a generator sieve $\calH_{n,-k}$ is fitted to the working outcome $\bbone(Y \leq \gamma)$, with a discriminator sieve $\calQ_{n,-k}$ as the adversary and an empirical $\calH$-norm penalty that selects, in the limit, the minimum-norm solution $h^\dagger(\gamma)$ from $\calH_0(\gamma)$. Common choices for the sieves include neural networks and reproducing kernel Hilbert spaces (RKHSs). For the dual nuisance, a first program solves the empirical analog of $\calP^*\calP[\xi]=\alpha_{\bfa}$ over a sieve $\Xi_{n,-k}\subseteq\calH$, and a second projects the solution onto a sieve $\widetilde\calQ_{n,-k}\subseteq\calL_2(\calC)$. Since $\calP[\xi] = q_{\bfa}^\dagger$ for every $\xi\in\Xi_0$ under Assumption \ref{asp:general-identification}(iii) \citep{Bennett2025}, the two steps recover the minimum-norm dual nuisance without selecting an element of $\Xi_0$. Every candidate primary nuisance is truncated at $\pm\overline M_h$, or to $[0,1]$ in Example \ref{ex:npiv} when $\mathrm{null}(\calP)=\{0\}$, as in Design 1 of \S\ref{sec:simulation}. Every candidate dual nuisance is truncated at $\pm\overline M_q$. %
\S\ref{S-sec:supp-minimax} of the Supplementary Material gives the programs.

\subsection{The doubly robust estimator} \label{subsec:quantile-estimation}

A direct implementation would solve $n^{-1}\sum_{k=1}^K\sum_{i\in\calI_k}\psi_{\bfa}^{\mathrm{un}}(y, y, \tau, \widehat\eta_k; \bfO_i) = 0$ in $y$ by a grid search, with nuisances fitted on the complement of each fold \citep{Cheng2025}, which requires refitting the primary nuisance at every grid point. Because the root would depend on the fitted primary nuisance at every threshold, its pointwise analysis would also need to control the empirical process indexed by all of these fits. In addition, the indicator $\bbone(Y\leq y)$ makes the estimating equation discontinuous in $y$, posing computational challenges \citep{He2023}. We therefore instead adopt the three-way cross-fitting of \citet{Kallus2024} and the kernel smoothing of \citet{He2023} in our proposed doubly robust (DR) estimator.

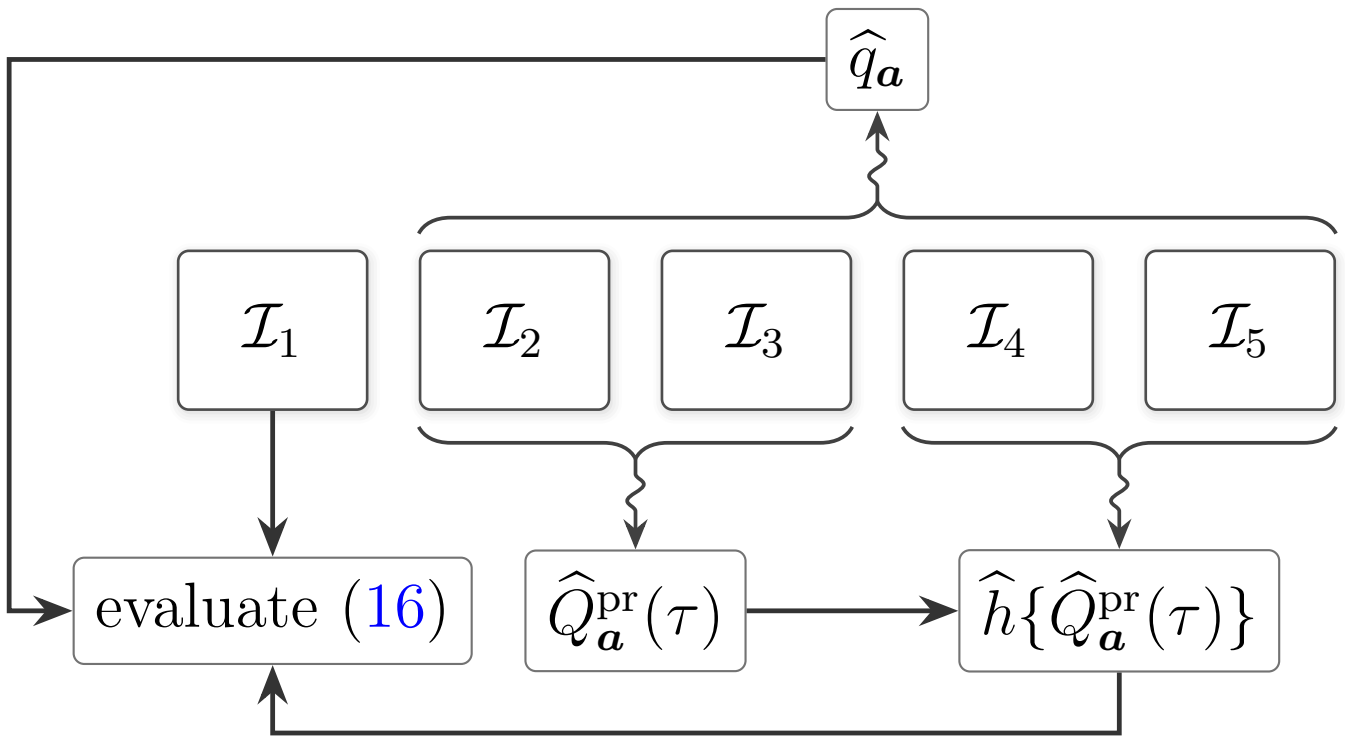
\begin{figure}[t]
    \centering
    \begin{tikzpicture}[
        >={Stealth[length=2.5mm, width=2mm]},
        fold/.style={draw=black!70, line width=0.5pt, rectangle, rounded corners=2pt, minimum width=1.25cm, minimum height=1.05cm, font=\normalsize, top color=white!4, bottom color=white!12, blur shadow={shadow blur steps=4, shadow xshift=0.4pt, shadow yshift=-0.6pt, shadow opacity=18}},
        nlab/.style={draw=black!55, line width=0.4pt, rectangle, rounded corners=2pt, inner sep=4pt, font=\normalsize, fill=white!8},
        clab/.style={draw=black!55, line width=0.4pt, rectangle, rounded corners=2pt, inner sep=4pt, font=\normalsize, fill=white!8},
        squig/.style={decorate, decoration={snake, amplitude=0.55mm, segment length=2.2mm, post length=2mm, pre length=1mm}, -{Stealth[length=2mm, width=1.6mm]}, line width=0.7pt, draw=black!75},
        arr/.style={-{Stealth[length=2.6mm, width=2mm]}, line width=0.9pt, draw=black!80},
        brc/.style={-, decorate, decoration={brace, amplitude=6pt, raise=3pt}, line width=0.7pt, draw=black!75}
    ]
    \node[fold] (O1) at (0,0)   {$\calI_1$};
    \node[fold] (O2) at (1.6,0) {$\calI_2$};
    \node[fold] (O3) at (3.2,0) {$\calI_3$};
    \node[fold] (O4) at (4.8,0) {$\calI_4$};
    \node[fold] (O5) at (6.4,0) {$\calI_5$};
    \draw[brc] (O2.north west) -- (O5.north east) coordinate[midway, above=9pt] (brTop);
    \node[nlab, above=6mm of brTop] (nuis) {$\widehat q_{\bfa}$};
    \draw[squig] (brTop) -- (nuis.south);
    \draw[brc, decoration={brace, amplitude=6pt, raise=3pt, mirror}] (O2.south west) -- (O3.south east) coordinate[midway, below=9pt] (br23);
    \draw[brc, decoration={brace, amplitude=6pt, raise=3pt, mirror}] (O4.south west) -- (O5.south east) coordinate[midway, below=9pt] (br45);
    \node[nlab, below=6mm of br23] (ipw)  {$\widehat Q_{\bfa}^{\mathrm{pr}}(\tau)$};
    \node[nlab] (mhat) at (br45 |- ipw) {$\widehat h\{\widehat Q_{\bfa}^{\mathrm{pr}}(\tau)\}$};
    \draw[squig] (br23) -- (ipw.north);
    \draw[squig] (br45) -- (mhat.north);
    \node[clab] (calc) at (O1 |- ipw) {evaluate \eqref{eq:dr-estimating}};
    \draw[arr] (O1.south) -- (calc.north);
    \draw[arr] (ipw.east) -- (mhat.west);
    \coordinate (mhatDown) at ($(mhat.south)+(0,-0.4)$);
    \coordinate (calcUnder) at (calc.south |- mhatDown);
    \draw[arr] (mhat.south) -- (mhatDown) -- (calcUnder) -- (calc.south);
    \coordinate (nuisLeft) at ($(nuis.west)+(-5.4,0)$);
    \coordinate (calcLeft) at (nuisLeft |- calc.west);
    \draw[arr] (nuis.west) -- (nuisLeft) -- (calcLeft) -- (calc.west);
    \end{tikzpicture}
    \caption{Three-way cross-fitting for the doubly robust estimator of Definition \ref{def:estimators}, with $K = 5$ folds and $k=1$.}
    \label{fig:crossfit}
\end{figure}

The three-way cross-fitting takes a random partition $\{\calI_1, \ldots, \calI_K\}$ of $\{1, \ldots, n\}$ with $K \geq 3$ and $||\calI_k|-n/K|\leq 1$. For each $k$, let $J_{-k,1} = \{1, \ldots, \lfloor K/2 \rfloor + k'\} \setminus \{k\}$ and $J_{-k,2} = \{\lfloor K/2 \rfloor + k' + 1, \ldots, K\} \setminus \{k\}$ with $k' = \bbone(k \leq \lfloor K/2 \rfloor)$, and let $\calI_{-k,j} = \bigcup_{l \in J_{-k,j}} \calI_l$, so that $\calI_k$, $\calI_{-k,1}$ and $\calI_{-k,2}$ partition $\{1,\ldots,n\}$ and $\calI_{-k}=\calI_{-k,1}\cup\calI_{-k,2}$. We use $\calI_{-k,1}$ to construct a preliminary quantile estimate $\widehat{Q}_{\bfa,k}^{\mathrm{pr}}(\tau)$ as the anchor, $\calI_{-k,2}$ to fit the primary nuisance $\widehat{h}_k\{\widehat{Q}_{\bfa,k}^{\mathrm{pr}}(\tau)\}$ to the working outcome $\bbone\{Y \leq \widehat Q_{\bfa,k}^{\mathrm{pr}}(\tau)\}$, $\calI_{-k}$ to fit the dual nuisance $\widehat{q}_{\bfa,k}$, and $\calI_{k}$ to evaluate the estimating equation. Figure \ref{fig:crossfit} illustrates the scheme. 

To construct $\widehat{Q}_{\bfa,k}^{\mathrm{pr}}(\tau)$, further split $\calI_{-k,1}$ into halves $\calI_{-k,1}^{(1)}$ and $\calI_{-k,1}^{(2)}$, and let $\widehat q_{\bfa,-k,1}$ be the dual nuisance fitted on $\calI_{-k,1}^{(1)}$. The dual nuisance-weighted distribution function is
\begin{align} \label{eq:dnw}
    \widehat F_{\bfa}^\mathrm{dnw}(y) = \frac{1}{|\calI_{-k,1}^{(2)}|} \sum_{i\in\calI_{-k,1}^{(2)}} \widehat q_{\bfa,-k,1}(\bfC_i) \bbone(Y_i \leq y),
\end{align}
the sample analog of the second equality in \eqref{eq:identification}. Because $\widehat q_{\bfa,-k,1}$ is not sign-restricted, \eqref{eq:dnw} need not be monotone. Let $\widehat F_{\bfa}^{\mathrm{dnw},\uparrow}$ be the increasing rearrangement \citep{Chernozhukov2010} of $\max[0, \min\{1, \widehat F_{\bfa}^\mathrm{dnw}(y)\}]$ over the empirical support of the outcome in $\calI_{-k,1}^{(2)}$. \S\ref{S-sec:supp-prelim-algo} of the Supplementary Material shows how to compute it. We obtain 
\begin{align} \label{eq:prelim}
\widehat Q_{\bfa,k}^\mathrm{pr}(\tau) = \inf \left\{ y : \widehat F_{\bfa}^{\mathrm{dnw},\uparrow}(y) \geq \tau \right\}. 
\end{align}

The kernel smoothing approach defines, for a continuously differentiable distribution function $\Phi$ and a bandwidth $u_n>0$, the smoothed estimating function
\begin{align} \label{eq:psi-smoothed}
    \psi_{\bfa}(\gamma, y, \tau, \eta; \bfO) = h(\gamma,\bfa,\bfS) - \tau + q_{\bfa}(\bfC) \left\{\Phi\left(\frac{y-Y}{u_n}\right) - h(\gamma,\bfA,\bfS)\right\}.
\end{align}

\begin{definition} \label{def:estimators}
    Let $\tau\in[\epsilon,1-\epsilon]$. %
    \noindent The {\bf DR} estimator, $\widehat Q_{\bfa}^{\mathrm{dr}}(\tau)$, is the smallest approximate root
   \begin{align} \label{eq:dr-root}
        \widehat Q_{\bfa}^{\mathrm{dr}}(\tau) = \inf\left\{ y \in \calY(\epsilon) : \widehat\Psi_{\bfa,n}(\tau, y) \geq 0 \right\}
    \end{align}of the estimating function
    \begin{align} \label{eq:dr-estimating}
        \widehat\Psi_{\bfa,n}(\tau, y) = \frac{1}{n}\sum_{k=1}^K\sum_{i\in\calI_k}\psi_{\bfa}\{\widehat Q_{\bfa,k}^{\mathrm{pr}}(\tau), y, \tau, \widehat\eta_k; \bfO_i\},
    \end{align}
    with the convention that the infimum of the empty set is $\sup\calY(\epsilon)$ and with $\widehat\eta_k = (\widehat h_k,\widehat q_{\bfa,k})$.

\end{definition}

The parameter $y$ in \eqref{eq:dr-estimating} does not index the primary nuisance, which is fitted once, at the anchor. The smoothing in \eqref{eq:psi-smoothed} makes \eqref{eq:dr-estimating} continuous in $y$, so a root exists if the estimating function changes sign. Equation \eqref{eq:dr-root} is part of the definition, because $\widehat q_{\bfa,k}$ is not sign-restricted, and $y\mapsto\widehat\Psi_{\bfa,n}(\tau,y)$ thus may have several roots. With probability tending to one, \eqref{eq:dr-root} gives an exact root at every $\tau$, and the estimated quantile curve may be rearranged without changing any first-order result (\S\ref{S-sec:supp-root} of the Supplementary Material).

\section{Asymptotic properties and inference} \label{sec:asymptotic}

\subsection{Pointwise results} \label{subsec:pointwise}

\begin{assumption} \label{asp:kernel-bandwidth}
    (i) $\Phi$ is a continuously differentiable distribution function whose derivative $\phi$ is bounded and symmetric about zero, with $\int |x|\Phi(-|x|)\rmd x < \infty$. (ii) $u_n \asymp n^{-r_u}$ with $1/4 < r_u < 1$.
\end{assumption}

\begin{assumption} \label{asp:pointwise}
    (i) For all $y\in\calY(\epsilon)$, $h^\dagger(y)\in\calR(\calP^*\calP)$, with $\sup_{y\in\calY(\epsilon)}\|(\calP^*\calP)^{-1}[h^\dagger(y)]\|_{\calH}\leq\overline M_{\mathsf p}<\infty$, where $(\calP^*\calP)^{-1}$ is the Moore--Penrose inverse restricted to $\mathrm{null}(\calP)^\perp$. (ii) There exist $\upsilon\in(0,1]$, a measurable $E_\dagger:\calA\times\calS\to[0,\infty)$ with $\|E_\dagger\|_{\calH}\leq\overline M_\dagger<\infty$, a $\bbP_{\bfA,\bfS}$-null set $\calV$ and a version of $h^\dagger(y)$ for each $y$ such that
    \begin{align*}
        \left|h^\dagger(y_2,\bfa',\bfs)-h^\dagger(y_1,\bfa',\bfs)\right| \leq E_\dagger(\bfa',\bfs)\,|y_2-y_1|^\upsilon
        \quad\text{for all }y_1,y_2\in\calY(\epsilon),\ (\bfa',\bfs)\notin\calV.
    \end{align*}
    (iii) For all $y\in\calY(\epsilon)$, $\|h^\dagger(y)\|_\infty\leq\overline M_h<\infty$.
\end{assumption}

\begin{assumption} \label{asp:rates}
    (i) For all $h\in\calH_{n,-k}$ and $q\in\widetilde\calQ_{n,-k}$, $k=1,\ldots,K$, $\|h\|_\infty\leq\overline M_h$ and $\|q\|_\infty \leq\overline M_q$. (ii) $\|\widehat q_{\bfa,k} - q_{\bfa}^\dagger\|_{\calL_2} = o_{\bbP}(n^{-r_q})$ and $\|\widehat q_{\bfa,-k,1} - q_{\bfa}^\dagger\|_{\calL_2} = o_{\bbP}(n^{-r_q})$ with $r_q > r_u/2$. (iii) $\sup_{y \in \calY(\epsilon)}\|\calP[\widehat h_k(y) - h^\dagger(y)]\|_{\calL_2} = o_{\bbP}(n^{-r_{\calP[h]}})$ with $r_{\calP[h]}>0$. (iv) $\sup_{y \in \calY(\epsilon)}\|\widehat h_k(y) - h^\dagger(y)\|_{\calH} = o_{\bbP}(n^{-r_h})$ with $r_h > 0$. (v) For $k=1,\ldots,K$, conditionally on $\calI_{-k}$ and on any internal randomness of the learner drawn once per fold, $\widehat h_k(\gamma)$ depends on $\gamma\in\calY(\epsilon)$ only through $\{\bbone(Y_i\leq\gamma)\}_{i\in\calI_{-k,2}}$.
\end{assumption}

Assumption \ref{asp:kernel-bandwidth}(ii) makes the smoothing bias $O(u_n^2)$ of order $o(n^{-1/2})$. We set $u_n = \widehat\sigma_Y n^{-0.26}$, with $\widehat\sigma_Y$ the sample standard deviation of the outcome, following \citet{Cheng2026}. Assumption \ref{asp:pointwise}(i) is the source condition on the primary nuisance, held uniformly along the trajectory, and Assumption \ref{asp:pointwise}(ii) bounds the increments of the trajectory by a square-integrable envelope. \S\ref{S-sec:supp-operator} of the Supplementary Material shows that it makes $y\mapsto h^\dagger(y)$ uniformly H\"older continuous in $\calH$ and the class $\{h^\dagger(y):y\in\calY(\epsilon)\}$ $\bbP$-Donsker. Assumption \ref{asp:rates}(i) holds by the truncation of \S\ref{subsec:flexible}. Assumption \ref{asp:rates}(iii) and (iv) are stated uniformly in $y$ because the primary nuisance is evaluated at the random anchor. In Example \ref{ex:npiv} with a binary treatment, if the conditional distribution functions solve the CMR and the first-stage partial $R^2$ is bounded away from zero, Assumption \ref{asp:pointwise} holds if the conditional densities of the potential outcomes given $\bfX$ are bounded, and Assumption \ref{asp:rates}(ii) holds for a plug-in dual nuisance built from three regressions estimated at the rate $o_{\bbP}(n^{-1/4})$ (Lemma \ref{S-lem:supp-binary-npiv} in \S\ref{S-sec:supp-examples}). In Example \ref{ex:pci}, Assumption \ref{asp:pointwise}(i) is a smoothness condition on the outcome bridges, and Assumption \ref{asp:rates}(ii)--(iv) are rates for bridge estimators as in \citet{Kallus2021}. Assumption \ref{asp:rates}(v) is used only for the uniform results of \S\ref{subsec:uniform}. 
\S\ref{S-subsec:supp-rate-status} of the Supplementary Material discusses these rates for the minimax programs.

\begin{lemma} \label{lem:prelim_consistency}
    Under Assumptions \ref{asp:overlap}--\ref{asp:pointwise} and \ref{asp:rates}(i)--(iv), $\sup_{\tau \in [\epsilon, 1-\epsilon]} |\widehat Q_{\bfa,k}^\mathrm{pr}(\tau) - Q_{\bfa}^\star(\tau)| = O_{\bbP}(n^{-r_{\mathrm{pr}}})$, where $r_{\mathrm{pr}} = \min(r_q, 1/2)$.
\end{lemma}

\S\ref{S-sec:supp-prelim-proof} of the Supplementary Material proves Lemma \ref{lem:prelim_consistency}. The preliminary estimator only uses the dual nuisance. Its error is the error of the fitted dual nuisance plus the sampling error of an average, so its rate is the slower of $n^{-r_q}$ and $n^{-1/2}$.

The interval for $Q_{\bfa}^\star(\tau)$ inverts the estimating function \eqref{eq:dr-estimating}. For $y\in\calY(\epsilon)$, let
\begin{align} \label{eq:score-variance}
    \widehat\sigma_{F,\bfa}^2(\tau,y) \equiv \frac{1}{n}\sum_{k=1}^K\sum_{i\in\calI_k}\left[\psi_{\bfa}\{\widehat Q_{\bfa,k}^{\mathrm{pr}}(\tau), y, \tau, \widehat\eta_k; \bfO_i\} - \widehat\Psi_{\bfa,n}(\tau,y)\right]^2
\end{align}
be the empirical variance of the summands of \eqref{eq:dr-estimating}. The level $1-\beta$ interval is
\begin{align} \label{eq:inversion-interval}
    \widehat\calC_{\bfa,1-\beta}(\tau) \equiv \left\{y\in\calY(\epsilon) : \sqrt n\,\left|\widehat\Psi_{\bfa,n}(\tau,y)\right| \leq z_{1-\beta/2}\,\widehat\sigma_{F,\bfa}(\tau,y)\right\},
\end{align}
the set of thresholds at which the test of $F_{\bfa}^\star(y)=\tau$ based on \eqref{eq:dr-estimating} does not reject. Because $\widehat\Psi_{\bfa,n}(\tau,\cdot)$ need not be monotone in $y$, this set can consist of several disjoint intervals in finite samples. We report the interval from its smallest to its largest element. When $\widehat\Psi_{\bfa,n}(\tau,\cdot)$ changes sign on $\calY(\epsilon)$, it is zero at $\widehat Q_{\bfa}^{\mathrm{dr}}(\tau)$, so this interval contains $\widehat Q_{\bfa}^{\mathrm{dr}}(\tau)$.

\begin{theorem} \label{thm:pointwise}
    Under Assumptions \ref{asp:overlap}--\ref{asp:pointwise} and \ref{asp:rates}(i)--(iv), for a fixed $\tau\in[\epsilon,1-\epsilon]$, $|\widehat Q_{\bfa}^{\mathrm{dr}}(\tau) - Q_{\bfa}^\star(\tau)| \overset{p}{\to} 0$. If, in addition,
    \begin{align} \label{eq:rate-condition}
        r_q + \min\left\{r_{\calP[h]},\, r_{\mathrm{pr}}\right\} \geq \tfrac12,
    \end{align}
    then
    \begin{align} \label{eq:pointwise-Bahadur}
        \sqrt n\left\{\widehat Q_{\bfa}^{\mathrm{dr}}(\tau)-Q_{\bfa}^\star(\tau)\right\} = -\frac{1}{\sqrt n}\sum_{i=1}^n\frac{\varphi_{F,\bfa}\{Q_{\bfa}^\star(\tau), \eta^\dagger; \bfO_i\}}{f_{\bfa}^\star\{Q_{\bfa}^\star(\tau)\}} + o_{\bbP}(1),
    \end{align}
    $\sqrt n\{\widehat Q_{\bfa}^{\mathrm{dr}}(\tau)-Q_{\bfa}^\star(\tau)\} \overset{d}{\to} \calN\{0,\sigma_{\bfa}^{\star2}(\tau)\}$ with $\sigma_{\bfa}^{\star2}(\tau) = \sigma_{F,\bfa}^{\star2}(\tau)/f_{\bfa}^\star\{Q_{\bfa}^\star(\tau)\}^2$ and $\sigma_{F,\bfa}^{\star2}(\tau) = \|\varphi_{F,\bfa}\{Q_{\bfa}^\star(\tau), \eta^\dagger; \bfO\}\|_{\calL_2}^2$, and
    \begin{align} \label{eq:inversion-coverage}
        \lim_{n\to\infty}\bbP\left\{Q_{\bfa}^\star(\tau)\in\widehat\calC_{\bfa,1-\beta}(\tau)\right\} = 1-\beta.
    \end{align}
\end{theorem}

\S\ref{S-sec:supp-pointwise} of the Supplementary Material proves Theorem \ref{thm:pointwise}. Lemma \ref{S-lem:hull-pointwise} in \S\ref{S-subsec:supp-variance} shows that the reported interval, from the smallest to the largest element of \eqref{eq:inversion-interval}, has the same asymptotic coverage. The estimator has the influence function of \eqref{eq:QTE-neyman}, and its asymptotic variance involves the counterfactual density. The interval in \eqref{eq:inversion-interval} avoids estimating such a density, which the literature \citep[e.g.,][]{Kallus2024, WangICLR2027} has noted is likely unstable and biased in finite samples. At $y=Q_{\bfa}^\star(\tau)$, the scaled estimating function $\sqrt n\,\widehat\Psi_{\bfa,n}(\tau,y)$ is asymptotically normal with variance $\sigma_{F,\bfa}^{\star2}(\tau)$, which is estimated by \eqref{eq:score-variance}, so the test that \eqref{eq:inversion-interval} inverts has asymptotic size $\beta$. In \eqref{eq:rate-condition}, the primary error is measured in the projected norm $\|\calP[\widehat h_k - h^\dagger]\|_{\calL_2}$, which does not suffer from the ill-posedness of $\calP$, so ill-posedness enters the product condition only through the dual rate $r_q$. The primary nuisance must still converge in $\calH$ at some polynomial rate, stated in Assumption \ref{asp:rates}(iv), but its exponent $r_h>0$ is arbitrary. Since $\min\{r_{\calP[h]},r_{\mathrm{pr}}\}\leq r_{\mathrm{pr}}\leq r_q$, condition \eqref{eq:rate-condition} implies $r_q\geq 1/4$.

\subsection{Double robustness} \label{subsec:double-robustness}

We now let the nuisance estimators converge to limits other than $\eta^\dagger$. Let $\widetilde\eta = (\widetilde h,\widetilde q_{\bfa})$, with $\widetilde h:\calY(\epsilon)\to\calH$ and $\widetilde q_{\bfa}\in\calL_2(\calC)$, and $\gamma^\infty \in \calY(\epsilon)$ respectively denote the limits of $\widehat\eta_k$ and of the anchor $\widehat Q_{\bfa,k}^{\mathrm{pr}}(\tau)$, in the sense of Assumption \ref{asp:misspec}(iv) below, and define
\begin{align} \label{eq:Psi-infty}
    \Psi_{\bfa}^\infty(y; \gamma^\infty, \widetilde\eta) \equiv \bbE\left\{\psi_{\bfa}^{\mathrm{un}}(\gamma^\infty, y, \tau, \widetilde\eta; \bfO)\right\}, \qquad y\in\calY(\epsilon).
\end{align}
We keep the anchor limit $\gamma^\infty$ as a separate argument. Since the anchor is computed from a dual nuisance, a dual nuisance outside $\calQ_0$ can also misplace it.

\begin{assumption} \label{asp:misspec}
    (i) The map $y \mapsto \widetilde h(y)$ is continuous on $\calY(\epsilon)$ in the $\calH$ norm. (ii) There exists a deterministic constant $\underline c > 0$ such that $\bbE[\widetilde q_{\bfa}(\bfC)\{F_{Y|\bfC}(y_2 | \bfC) - F_{Y|\bfC}(y_1 | \bfC)\}] \geq \underline c\,(y_2 - y_1)$ for all $y_1 \leq y_2$ in $\calY(\epsilon)$. (iii) The function in \eqref{eq:Psi-infty} has a root in the interior of $\calY(\epsilon)$. (iv) The anchor limit $\gamma^\infty$ lies in the interior of $\calY(\epsilon)$, and $\sup_{y\in\calY(\epsilon)}\|\widehat h_k(y) - \widetilde h(y)\|_{\calH}$, $\|\widehat q_{\bfa,k} - \widetilde q_{\bfa}\|_{\calL_2}$ and $|\widehat Q_{\bfa,k}^{\mathrm{pr}}(\tau) - \gamma^\infty|$ are $o_{\bbP}(1)$ for $k=1,\ldots,K$.
\end{assumption}

By \eqref{eq:master-increment}, part (ii) bounds the slope of $\Psi_{\bfa}^\infty$ from below, so a misspecified dual nuisance cannot create spurious roots. It holds with $\underline c = \inf_{y\in\calY(\epsilon)} f_{\bfa}^\star(y)$ for every $\widetilde q_{\bfa} \in \calQ_0$.

\begin{theorem} \label{thm:dr}
    Under Assumptions \ref{asp:overlap}--\ref{asp:kernel-bandwidth}, \ref{asp:pointwise}(iii), \ref{asp:rates}(i) and \ref{asp:misspec}, the root $y^\infty$ of $\Psi_{\bfa}^\infty(\cdot\,;\gamma^\infty,\widetilde\eta)$ is unique, $\widehat Q_{\bfa}^{\mathrm{dr}}(\tau) \overset{p}{\to} y^\infty$, and
    \begin{align} \label{eq:dr-bias}
        \left|y^\infty - Q_{\bfa}^\star(\tau)\right|
        &\leq \frac{1}{\underline c} \left| \left\langle \widetilde q_{\bfa} - q_{\bfa}^\dagger,\; \calP\left[h^\dagger\{Q_{\bfa}^\star(\tau)\} - \widetilde h(\gamma^\infty)\right] \right\rangle_{\calL_2} \right| \nonumber \\
        &\leq \frac{1}{\underline c}\,\mathrm{dist}_{\calL_2}\left(\widetilde q_{\bfa}, \calQ_0\right) \left\|\calP\left[h^\dagger\{Q_{\bfa}^\star(\tau)\} - \widetilde h(\gamma^\infty)\right]\right\|_{\calL_2},
    \end{align}
    where $\mathrm{dist}_{\calL_2}(\widetilde q_{\bfa}, \calQ_0) = \inf_{q \in \calQ_0}\|\widetilde q_{\bfa} - q\|_{\calL_2}$.
\end{theorem}

Theorem \ref{thm:dr} does not assume the rates of Assumption \ref{asp:rates}(ii)--(iv), since the limits differ from $\eta^\dagger$. Displacements of $\widetilde q_{\bfa}$ along $\calQ_0$ lie in $\mathrm{null}(\calP^*)$ and are removed by the inner product, so the distance to $\calQ_0$, not the distance to $q_{\bfa}^\dagger$, measures the dual error. Three regimes follow.

\begin{corollary}[Dual nuisance correct] \label{coro:dr-regime1}
    If $\widetilde q_{\bfa} \in \calQ_0$, the bias in \eqref{eq:dr-bias} is zero for every $\widetilde h(\gamma^\infty) \in \calH$ and anchor limit $\gamma^\infty \in \calY(\epsilon)$, and $\widehat Q_{\bfa}^{\mathrm{dr}}(\tau) \overset{p}{\to} Q_{\bfa}^\star(\tau)$ for every such $\widetilde h$ that satisfies the conditions of Theorem \ref{thm:dr}.
\end{corollary}

\begin{corollary}[Primary nuisance and anchor correct] \label{coro:dr-regime2}
    If $\widetilde h(\gamma^\infty) \in \calH_0\{Q_{\bfa}^\star(\tau)\}$, the bias in \eqref{eq:dr-bias} is zero for every $\widetilde q_{\bfa} \in \calL_2(\calC)$, and $\widehat Q_{\bfa}^{\mathrm{dr}}(\tau) \overset{p}{\to} Q_{\bfa}^\star(\tau)$ for every such $\widetilde q_{\bfa}$ that satisfies the conditions of Theorem \ref{thm:dr}.
\end{corollary}

\begin{corollary}[Primary nuisance correct, dual nuisance and anchor incorrect] \label{coro:dr-regime3}
    Suppose $\widetilde h(\gamma^\infty) \in \calH_0(\gamma^\infty)$. Then,
    \begin{align} \label{eq:dr-product-bias}
        \left|y^\infty - Q_{\bfa}^\star(\tau)\right| \leq \frac{\overline M_{f|\bfC}}{\underline c}\, \mathrm{dist}_{\calL_2}\left(\widetilde q_{\bfa}, \calQ_0\right)\, \left|\gamma^\infty - Q_{\bfa}^\star(\tau)\right|.
    \end{align}
    If, in addition, $\gamma^\infty$ solves $\bbE\{\widetilde q_{\bfa}(\bfC)\bbone(Y \leq \gamma^\infty)\} = \tau$, then $|\gamma^\infty - Q_{\bfa}^\star(\tau)| \leq \underline c^{-1}\mathrm{dist}_{\calL_2}(\widetilde q_{\bfa}, \calQ_0)$ and
    \begin{align} \label{eq:dr-quadratic-bias}
        \left|y^\infty - Q_{\bfa}^\star(\tau)\right| \leq \frac{\overline M_{f|\bfC}}{\underline c^{\,2}}\, \mathrm{dist}_{\calL_2}\left(\widetilde q_{\bfa}, \calQ_0\right)^2 .
    \end{align}
\end{corollary}

\S\ref{S-sec:supp-dr} of the Supplementary Material proves Theorem \ref{thm:dr} and Corollaries \ref{coro:dr-regime1}--\ref{coro:dr-regime3}. Corollary \ref{coro:dr-regime1} only requires that the limiting dual nuisance solve the adjoint equation, not that it equals $q_{\bfa}^\dagger$, paralleling the proximal double robustness of \citet[Theorem 3.1]{Cui2024} for Example \ref{ex:pci}. It also allows the preliminary estimator to be inconsistent, because the anchor drops out of \eqref{eq:master-identity} when $\widetilde q_{\bfa} \in \calQ_0$. Corollary \ref{coro:dr-regime2} is the mirror image. The procedure reaches this regime if the preliminary estimator of Definition \ref{def:estimators} is consistent. Corollary \ref{coro:dr-regime3} covers the generic consequence of a misspecified dual nuisance when the primary nuisance is correct. The same error enters the anchor at first order and the estimator at second order. Theorem \ref{thm:dr} concerns consistency only. Under misspecification, \eqref{eq:pointwise-Bahadur} need not hold, and the interval \eqref{eq:inversion-interval} need not attain its nominal coverage.

\subsection{Uniform results} \label{subsec:uniform}

The uniform theory must also control the complexity of the realized path $\{\widehat h_k(\gamma):\gamma\in\calY(\epsilon)\}$ conditionally on $\calI_{-k}$. Assumption \ref{asp:rates}(v) requires that the learner depend on the anchor only through the working outcomes $\bbone(Y_i\leq\gamma)$. As $\gamma$ moves, these change only when $\gamma$ crosses an observed outcome, so the path takes at most $m_k+1$ values, where $m_k$ is the number of distinct outcomes in $\calI_{-k,2}$. Its covering numbers are therefore at most $n+1$ at every radius (Lemma \ref{S-lem:supp-finite-path} in \S\ref{S-subsec:supp-primitive} of the Supplementary Material). The minimax estimators of \S\ref{subsec:flexible} satisfy Assumption \ref{asp:rates}(v).

\begin{theorem} \label{thm:uniform}
    Under Assumptions \ref{asp:overlap}--\ref{asp:rates}, $\sup_{\tau\in[\epsilon,1-\epsilon]}|\widehat Q_{\bfa}^{\mathrm{dr}}(\tau)-Q_{\bfa}^\star(\tau)| \overset{p}{\to} 0$. If, in addition, \eqref{eq:rate-condition} holds, then \eqref{eq:pointwise-Bahadur} holds uniformly over $\tau\in[\epsilon,1-\epsilon]$, and $\sqrt n\{\widehat Q_{\bfa}^\mathrm{dr}(\cdot)-Q_{\bfa}^\star(\cdot)\}\rightsquigarrow \bbG_{Q,\bfa}(\cdot)$ in $\ell^\infty([\epsilon,1-\epsilon])$, where $\bbG_{Q,\bfa}$ is a tight mean-zero Gaussian process with covariance function
    \begin{align*}
        \Sigma_{Q,\bfa}^\star(\tau_1,\tau_2) = \frac{\bbE [ \varphi_{F,\bfa}\{Q_{\bfa}^\star(\tau_1),\eta^\dagger;\bfO\} \varphi_{F,\bfa}\{Q_{\bfa}^\star(\tau_2),\eta^\dagger;\bfO\}]}{f_{\bfa}^\star\{Q_{\bfa}^\star(\tau_1)\} f_{\bfa}^\star\{Q_{\bfa}^\star(\tau_2)\}}.
    \end{align*}
    In addition, $\sup_{\tau}|\widehat\sigma_{F,\bfa}^2\{\tau,Q_{\bfa}^\star(\tau)\} -\sigma_{F,\bfa}^{\star2}(\tau)| \overset{p}{\to} 0$, and
    \begin{align} \label{eq:studentized-score}
        \frac{\sqrt n\,\widehat\Psi_{\bfa,n}\{\tau,Q_{\bfa}^\star(\tau)\}}{\widehat\sigma_{F,\bfa}\{\tau,Q_{\bfa}^\star(\tau)\}} \rightsquigarrow \bbZ_{\bfa}(\tau) \quad\text{in } \ell^\infty([\epsilon,1-\epsilon]),
    \end{align}
    where $\bbZ_{\bfa}$ is a tight mean-zero Gaussian process with unit variance and covariance function $\bbE [ \varphi_{F,\bfa}\{Q_{\bfa}^\star(\tau_1),\eta^\dagger;\bfO\} \varphi_{F,\bfa}\{Q_{\bfa}^\star(\tau_2),\eta^\dagger;\bfO\}]/\{\sigma_{F,\bfa}^\star(\tau_1)\sigma_{F,\bfa}^\star(\tau_2)\}$.
\end{theorem}

The uniform band inverts the same test at all quantile levels at once. Let $c_{1-\beta}$ be the $(1-\beta)$-quantile of $\sup_{\tau}|\bbZ_{\bfa}(\tau)|$. We estimate it with a cross-fitted multiplier bootstrap. Let $(\zeta_1, \ldots, \zeta_n)$ be independent Rademacher variables, independent of the data $\calD_n$, write $\widehat\psi_{i}(\tau) = \psi_{\bfa}\{\widehat Q_{\bfa,k}^{\mathrm{pr}}(\tau), \widehat Q_{\bfa}^{\mathrm{dr}}(\tau), \tau, \widehat\eta_k; \bfO_i\}$ for $i\in\calI_k$, and let
\begin{align} \label{eq:multiplier-process}
    \widehat\bbZ_{\bfa,n}^*(\tau) = \frac{1}{\sqrt n} \sum_{i=1}^n \zeta_i \frac{\widehat\psi_{i}(\tau) - \widehat\Psi_{\bfa,n}\{\tau,\widehat Q_{\bfa}^{\mathrm{dr}}(\tau)\}}{\widehat \sigma_{F,\bfa}\{\tau,\widehat Q_{\bfa}^{\mathrm{dr}}(\tau)\}}.
\end{align}
The critical value $\widehat c_{1-\beta}$ is the conditional $(1-\beta)$-quantile of $\sup_{\tau}|\widehat\bbZ_{\bfa,n}^*(\tau)|$ given $\calD_n$, and the band is
\begin{align} \label{eq:inversion-band}
    \widehat\bbB_{\bfa,1-\beta}(\tau) \equiv \left\{y\in\calY(\epsilon) : \sqrt n\,\left|\widehat\Psi_{\bfa,n}(\tau,y)\right| \leq \widehat c_{1-\beta}\,\widehat\sigma_{F,\bfa}(\tau,y)\right\}, \qquad \tau\in[\epsilon,1-\epsilon].
\end{align}
For the contrast of two levels $\bfa\neq\bfa'$ in $\calA_0$, let $\widehat c_{1-\beta}^{\,\bfa,\bfa'}$ be the conditional $(1-\beta)$-quantile of $\max\{\sup_{\tau}|\widehat\bbZ_{\bfa,n}^*(\tau)|, \sup_{\tau}|\widehat\bbZ_{\bfa',n}^*(\tau)|\}$, computed with the same multipliers for both levels, and let $\widehat\bbB_{\bfa}^{\,\bfa,\bfa'}$ and $\widehat\bbB_{\bfa'}^{\,\bfa,\bfa'}$ be the bands in \eqref{eq:inversion-band} with this critical value. The band for $\Delta Q_{\bfa,\bfa'}(\tau)$ is
\begin{align} \label{eq:contrast-band}
    \widehat\bbB_{\Delta,1-\beta}(\tau) \equiv \left[\inf \widehat\bbB_{\bfa}^{\,\bfa,\bfa'}(\tau) - \sup \widehat\bbB_{\bfa'}^{\,\bfa,\bfa'}(\tau),\ \sup \widehat\bbB_{\bfa}^{\,\bfa,\bfa'}(\tau) - \inf \widehat\bbB_{\bfa'}^{\,\bfa,\bfa'}(\tau)\right].
\end{align}

\begin{theorem} \label{thm:multiplier-bootstrap}
    Under Assumptions \ref{asp:overlap}--\ref{asp:rates} and \eqref{eq:rate-condition}, $\widehat\bbZ_{\bfa,n}^*(\cdot)$ converges weakly to $\bbZ_{\bfa}(\cdot)$ conditionally on $\calD_n$ in probability, $\widehat c_{1-\beta} \overset{p}{\to} c_{1-\beta}$, and
    \begin{align} \label{eq:band-coverage}
        \lim_{n \to \infty} \bbP\left\{ Q_{\bfa}^\star(\tau)\in\widehat\bbB_{\bfa,1-\beta}(\tau) \text{ for all } \tau \in [\epsilon, 1-\epsilon] \right\} = 1 - \beta.
    \end{align}
    If the assumptions hold for $\bfa$ and $\bfa'$, then
    \begin{align} \label{eq:contrast-coverage}
        \liminf_{n \to \infty} \bbP\left\{ \Delta Q_{\bfa,\bfa'}(\tau)\in\widehat\bbB_{\Delta,1-\beta}(\tau) \text{ for all } \tau \in [\epsilon, 1-\epsilon] \right\} \geq 1 - \beta.
    \end{align}
\end{theorem}

\S\ref{S-sec:supp-uniform} and \S\ref{S-sec:supp-bootstrap} of the Supplementary Material prove Theorems \ref{thm:uniform} and \ref{thm:multiplier-bootstrap}. The bootstrap perturbs the estimated summands but does not refit the nuisances. The counterfactual density cancels from the studentized process in \eqref{eq:studentized-score}, so neither the critical value nor the band needs it. The band for each counterfactual quantile is asymptotically exact. Lemma \ref{S-lem:hull-band} in \S\ref{S-subsec:supp-boot-coverage} shows that the reported band, from the smallest to the largest element of \eqref{eq:inversion-band} at each level, has the same asymptotic coverage. The band for the contrast is built from the bands of the two quantile curves. If both curves lie inside their respective bands, the contrast lies inside its band. The contrast can also lie inside its band when the two curves miss their bands in the same direction, so its asymptotic coverage is at least the nominal level. Fixing $\tau$ in this construction gives a pointwise interval for $\Delta Q_{\bfa,\bfa'}(\tau)$ with the same guarantee. In practice, the suprema are taken over a finite grid of levels. Theorems \ref{thm:uniform} and \ref{thm:multiplier-bootstrap} hold with $[\epsilon,1-\epsilon]$ replaced by any closed subset, so the band is simultaneous over that grid.

\section{Simulation study} \label{sec:simulation}

We evaluate the developed DR estimator in three designs. Design 1 is an NPIV design in Example \ref{ex:npiv} with a binary treatment. In this design, $\calP$ is injective and $\mathrm{null}(\calP^*)$ is nontrivial, so $\calH_0(y)$ is a singleton but not $\calQ_0$. Designs 2 and 3 are PCI designs in Example \ref{ex:pci} with two and three treatment levels, respectively. In these designs, $\mathrm{null}(\calP)$ is nontrivial as well, so neither $\calH_0(y)$ nor $\calQ_0$ is a singleton. Each design uses $n\in\{500,1000,2000\}$ and 1000 replications. For each design, we report the bias and pointwise coverage of the estimators at fixed quantile levels and the coverage of the uniform bands. We also assess double robustness in two ways, i.e., in one, we break the nuisance functions on purpose, and in the other, we replace them with functions whose limits are known in closed form. This section reports Design 1. \S\ref{S-subsec:supp-sim-pci} and \S\ref{S-subsec:supp-sim-pci3} of the Supplementary Material report Designs 2 and 3. In all three designs, the DR estimator is nearly unbiased, and its intervals achieve coverage close to the nominal level, whereas conventional estimators that ignore the unmeasured confounding are biased. 

In Design 1, the covariates $\bfX = (X_1,X_2)$ are independent and uniform on $[-1,1]$, and the instrument $Z$ is uniform on $\{1,2,3\}$, independent of $\bfX$. A binary unmeasured confounder $U$ satisfies $\bbP(U=1 | \bfX=\bfx) = \mathrm{expit}(x_1-x_2)$, so that $U\perp Z\,|\,\bfX$. The treatment satisfies $\bbP(A=1 | U=u, \bfX=\bfx, Z=z) = \mathrm{expit}\{-1 + 2.5u + 0.25(x_1+x_2) + (z-2)\}$. Given $(U,\bfX)=(u,\bfx)$, the potential outcome $Y(a)$ has the density $1 + \{-0.25 + 0.55a + 0.08(x_1-x_2) + 0.45(2u-1)\}(2y-1)$ on $[0,1]$, and $\{Y(0),Y(1)\}\perp(A,Z)\,|\,(U,\bfX)$. The density jumps at $0$ and $1$, which lie outside the range of the quantiles evaluated. 

Both nuisance functions are fitted via the minimax programs of \S\ref{subsec:flexible} over RKHS sieves with Gaussian kernels, whose bandwidths are set by the median heuristic. For a fitting fold of size $N$, each sieve is spanned by the kernel functions at $m_N = \min(N, \lceil 20 N^{1/2}\rceil)$ points drawn at random from that fold, once per fold. Each program then reduces to an $m_N$-dimensional linear system. The penalties are set as $\lambda_n^q = \lambda_n^\xi = \widetilde\lambda_n^q = 0.01 N^{-0.8}$, $\lambda_n^h = 0.01 N^{-1}$ and $\mu_n = 0.5 N^{-0.8}$. The primary nuisance is truncated to $[0,1]$ and the dual nuisance at $\pm20$. We use $K=5$ folds, the standard normal $\Phi$ and $u_n = \widehat\sigma_Y n^{-0.26}$. 
The uniform band is \eqref{eq:inversion-band} over 17 levels $\tau \in \{0.10, 0.15, \ldots, 0.90\}$, with the critical value computed from 1000 draws of the Rademacher multipliers. With 1000 replications, the Monte Carlo standard error of a coverage near $95\%$ is about $0.7$ percentage points.

Besides the DR estimator, we report three baseline estimators: the preliminary estimator (\textsc{PR}), the bridge estimator (\textsc{BR}), and the classical DR estimator (\textsc{CL}). PR applies the preliminary quantile estimator in \S\ref{subsec:quantile-estimation} on the full sample, which uses the dual nuisance only. BR is a primary nuisance-only plug-in estimator in the spirit of \citet{Horowitz2007} and \citet{ChenPouzo2012}. CL is the conventional DR estimator of \citet{Cheng2025} under conditional ignorability, which excludes $Z$ and computes DR with $\bfS = \bfX$ and $\bfC = (A,\bfX)$.  PR and BR are not doubly robust, and CL does not handle unmeasured confounding. \S\ref{S-sec:supp-simulations} of the Supplementary Material gives the implementation details of the baselines and additional results for Design 1.

Table \ref{tab:sim-pointwise} reports the pointwise results. They agree with Theorem \ref{thm:pointwise}. 
DR is nearly unbiased at every sample size, and its interval has coverage between $92.9\%$ and $95.1\%$. The interval of PR has coverage above the nominal level and is wider than that of DR. BR is nearly unbiased in this design. CL has a bias that does not shrink with $n$, so the coverage of its interval falls as $n$ grows.

\begin{table}[htbp]
    \centering
    \caption{Design 1. Pointwise performance of the proposed DR estimator and three benchmarks (PR, BR, and CL).}
    \label{tab:sim-pointwise}
    \footnotesize
    \setlength{\tabcolsep}{3.5pt}
    \begin{tabular}{@{}llrrrrcrrrrcrrrr@{}}
        \toprule
        \multicolumn{16}{@{}l}{$\bfa=0$} \\
        & & \multicolumn{4}{c}{$\tau=0.25$} && \multicolumn{4}{c}{$\tau=0.50$} && \multicolumn{4}{c}{$\tau=0.75$} \\
        \cmidrule(lr){3-6} \cmidrule(lr){8-11} \cmidrule(lr){13-16}
        $n$ & & Bias & SD & CP & Width && Bias & SD & CP & Width && Bias & SD & CP & Width \\
        \midrule
        500 & \textsc{DR} & 0.008 & 0.075 & 93.5 & 0.264 && 0.007 & 0.092 & 93.3 & 0.341 && 0.001 & 0.093 & 93.9 & 0.346 \\
         & \textsc{PR} & 0.021 & 0.068 & 95.1 & 0.273 && 0.026 & 0.100 & 96.0 & 0.418 && 0.052 & 0.134 & 97.0 & 0.461 \\
         & \textsc{BR} & -0.002 & 0.053 & --- & --- && -0.001 & 0.071 & --- & --- && -0.003 & 0.074 & --- & --- \\
         & \textsc{CL} & -0.026 & 0.022 & 75.9 & 0.082 && -0.048 & 0.030 & 64.6 & 0.117 && -0.054 & 0.033 & 62.1 & 0.133 \\
        \addlinespace[0.3em]
        1000 & \textsc{DR} & 0.004 & 0.048 & 95.1 & 0.183 && 0.005 & 0.067 & 94.0 & 0.249 && 0.002 & 0.069 & 93.4 & 0.258 \\
         & \textsc{PR} & 0.010 & 0.047 & 95.4 & 0.191 && 0.013 & 0.069 & 97.7 & 0.307 && 0.028 & 0.101 & 98.6 & 0.402 \\
         & \textsc{BR} & 0.000 & 0.040 & --- & --- && 0.000 & 0.056 & --- & --- && -0.002 & 0.059 & --- & --- \\
         & \textsc{CL} & -0.026 & 0.015 & 60.9 & 0.058 && -0.048 & 0.022 & 39.8 & 0.082 && -0.054 & 0.024 & 35.2 & 0.092 \\
        \addlinespace[0.3em]
        2000 & \textsc{DR} & 0.003 & 0.033 & 93.7 & 0.123 && 0.003 & 0.045 & 94.6 & 0.173 && 0.001 & 0.050 & 95.1 & 0.186 \\
         & \textsc{PR} & 0.005 & 0.033 & 95.8 & 0.133 && 0.007 & 0.045 & 97.4 & 0.217 && 0.007 & 0.059 & 99.5 & 0.309 \\
         & \textsc{BR} & 0.002 & 0.031 & --- & --- && 0.003 & 0.041 & --- & --- && 0.001 & 0.045 & --- & --- \\
         & \textsc{CL} & -0.027 & 0.011 & 30.0 & 0.041 && -0.049 & 0.015 & 11.7 & 0.058 && -0.054 & 0.016 & 9.6 & 0.065 \\
        \midrule
        \multicolumn{16}{@{}l}{$\bfa=1$} \\
        & & \multicolumn{4}{c}{$\tau=0.25$} && \multicolumn{4}{c}{$\tau=0.50$} && \multicolumn{4}{c}{$\tau=0.75$} \\
        \cmidrule(lr){3-6} \cmidrule(lr){8-11} \cmidrule(lr){13-16}
        $n$ & & Bias & SD & CP & Width && Bias & SD & CP & Width && Bias & SD & CP & Width \\
        \midrule
        500 & \textsc{DR} & 0.001 & 0.079 & 92.9 & 0.287 && -0.008 & 0.076 & 93.6 & 0.279 && -0.008 & 0.057 & 94.3 & 0.213 \\
         & \textsc{PR} & -0.010 & 0.075 & 96.7 & 0.303 && -0.016 & 0.086 & 97.1 & 0.367 && 0.007 & 0.097 & 97.0 & 0.358 \\
         & \textsc{BR} & -0.001 & 0.064 & --- & --- && -0.001 & 0.060 & --- & --- && 0.000 & 0.044 & --- & --- \\
         & \textsc{CL} & 0.045 & 0.030 & 64.2 & 0.117 && 0.039 & 0.027 & 69.8 & 0.105 && 0.020 & 0.019 & 83.5 & 0.075 \\
        \addlinespace[0.3em]
        1000 & \textsc{DR} & 0.002 & 0.057 & 92.9 & 0.211 && -0.002 & 0.054 & 94.1 & 0.201 && -0.003 & 0.040 & 93.8 & 0.151 \\
         & \textsc{PR} & -0.009 & 0.056 & 97.7 & 0.231 && -0.014 & 0.059 & 98.2 & 0.278 && -0.002 & 0.065 & 99.3 & 0.296 \\
         & \textsc{BR} & -0.003 & 0.051 & --- & --- && -0.002 & 0.046 & --- & --- && -0.001 & 0.034 & --- & --- \\
         & \textsc{CL} & 0.044 & 0.022 & 42.0 & 0.082 && 0.039 & 0.018 & 45.9 & 0.074 && 0.021 & 0.013 & 68.0 & 0.052 \\
        \addlinespace[0.3em]
        2000 & \textsc{DR} & -0.001 & 0.039 & 94.6 & 0.150 && -0.001 & 0.037 & 94.5 & 0.141 && -0.002 & 0.028 & 94.1 & 0.104 \\
         & \textsc{PR} & -0.007 & 0.038 & 97.2 & 0.174 && -0.008 & 0.040 & 99.2 & 0.205 && -0.005 & 0.037 & 99.7 & 0.216 \\
         & \textsc{BR} & -0.003 & 0.037 & --- & --- && -0.002 & 0.035 & --- & --- && -0.001 & 0.026 & --- & --- \\
         & \textsc{CL} & 0.046 & 0.015 & 13.7 & 0.058 && 0.040 & 0.013 & 16.1 & 0.052 && 0.021 & 0.009 & 41.8 & 0.037 \\
        \bottomrule
    \end{tabular}
    
    \vspace{1ex}
    
    \parbox{\textwidth}{\footnotesize \textit{Notes:} Bias and SD are the Monte Carlo bias and standard deviation over 1000 replications. CP is the coverage, in percent, of the nominal $95\%$ interval, and Width is its average width. The pointwise interval of \textsc{DR} and \textsc{CL} is \eqref{eq:inversion-interval}, and that of \textsc{PR} inverts the test based on the dual nuisance-weighted estimating function. \textsc{BR} has no interval. The largest Monte Carlo standard error of CP is 1.6. At $\tau=0.25,0.50,0.75$ the true quantiles are $Q_{0}^\star(\tau)=0.209, 0.438, 0.697$ and $Q_{1}^\star(\tau)=0.315, 0.573, 0.798$.}
\end{table}

Table \ref{tab:sim-break} reports the estimators at $n=2000$ when nuisance functions are deliberately broken. \S\ref{S-subsec:supp-sim-dr-tests} of the Supplementary Material describes the scenarios. The results agree with Corollaries \ref{coro:dr-regime1}--\ref{coro:dr-regime3}. \textsc{DR} stays nearly unbiased when the primary nuisance is broken, when the dual nuisance is broken, and when the dual nuisance and the anchor are broken together. It is biased when both nuisance functions are broken. \textsc{PR} with the dual nuisance broken and \textsc{BR} with the primary nuisance broken are biased at most combinations of level and treatment.

\begin{table}[htbp]
    \centering
    \caption{Design 1. Bias of the estimators when nuisance functions are broken, $n=2000$.}
    \label{tab:sim-break}
    \footnotesize
    \begin{tabular}{@{}lrrcrrcrr@{}}
        \toprule
        \multicolumn{9}{@{}l}{$\bfa=0$} \\
        & \multicolumn{2}{c}{$\tau=0.25$} && \multicolumn{2}{c}{$\tau=0.50$} && \multicolumn{2}{c}{$\tau=0.75$} \\
        \cmidrule(lr){2-3} \cmidrule(lr){5-6} \cmidrule(lr){8-9}
        Scenario & Bias & SD && Bias & SD && Bias & SD \\
        \midrule
        \textsc{DR}, $h$ broken & 0.006 & 0.036 && 0.007 & 0.048 && 0.005 & 0.051 \\
        \textsc{DR}, $q_{\bfa}$ broken & 0.005 & 0.069 && 0.012 & 0.087 && 0.011 & 0.080 \\
        \textsc{DR}, $q_{\bfa}$ and anchor broken & -0.003 & 0.073 && 0.013 & 0.089 && 0.013 & 0.076 \\
        \textsc{DR}, $h$ and $q_{\bfa}$ broken & 0.054 & 0.068 && 0.075 & 0.082 && 0.059 & 0.073 \\
        \textsc{PR}, $q_{\bfa}$ broken & 0.065 & 0.080 && 0.091 & 0.117 && 0.079 & 0.129 \\
        \textsc{BR}, $h$ broken & 0.010 & 0.020 && 0.074 & 0.029 && 0.098 & 0.018 \\
        \midrule
        \multicolumn{9}{@{}l}{$\bfa=1$} \\
        & \multicolumn{2}{c}{$\tau=0.25$} && \multicolumn{2}{c}{$\tau=0.50$} && \multicolumn{2}{c}{$\tau=0.75$} \\
        \cmidrule(lr){2-3} \cmidrule(lr){5-6} \cmidrule(lr){8-9}
        Scenario & Bias & SD && Bias & SD && Bias & SD \\
        \midrule
        \textsc{DR}, $h$ broken & -0.004 & 0.042 && -0.004 & 0.039 && -0.004 & 0.030 \\
        \textsc{DR}, $q_{\bfa}$ broken & -0.003 & 0.070 && -0.008 & 0.074 && -0.009 & 0.062 \\
        \textsc{DR}, $q_{\bfa}$ and anchor broken & -0.005 & 0.070 && -0.008 & 0.075 && -0.009 & 0.064 \\
        \textsc{DR}, $h$ and $q_{\bfa}$ broken & -0.054 & 0.064 && -0.063 & 0.072 && -0.044 & 0.062 \\
        \textsc{PR}, $q_{\bfa}$ broken & -0.040 & 0.068 && -0.039 & 0.099 && -0.015 & 0.115 \\
        \textsc{BR}, $h$ broken & -0.096 & 0.020 && -0.061 & 0.029 && -0.003 & 0.018 \\
        \bottomrule
    \end{tabular}

    \vspace{1ex}
    
    \parbox{\textwidth}{\footnotesize \textit{Notes:} A broken primary nuisance is fitted and evaluated with $(\bfA,\bfX)$ replaced by independent noise, and a broken dual nuisance with $(\bfX,Z)$ replaced by independent noise. When the anchor is broken, the preliminary estimate is computed from the broken dual nuisance. Bias and SD are over 1000 replications. The largest Monte Carlo standard error of Bias is 0.004.}
\end{table}

\begin{figure}[htbp]
    \centering
    \includegraphics[width=\textwidth]{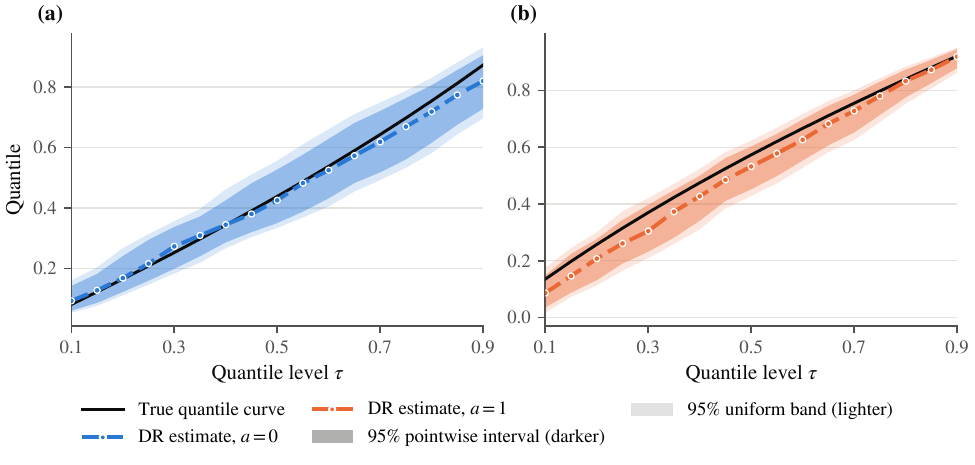}
    \caption{Design 1, $n=2000$. True quantile curve (solid), \textsc{DR} estimate (dashed), $95\%$ pointwise intervals \eqref{eq:inversion-interval} (darker shading) and $95\%$ uniform band \eqref{eq:inversion-band} (lighter shading), for (a) $\bfa=0$ and (b) $\bfa=1$. The replication shown is the one whose root mean squared error over the 17 levels, averaged over the two treatment levels, is closest to the median over replications.}
    \label{fig:sim-band}
\end{figure}

Table \ref{tab:sim-band} and Figure \ref{fig:sim-band} report the uniform bands for DR. The simultaneous coverage lies between $93.0\%$ and $94.2\%$, slightly below the nominal level. The critical values exceed the pointwise value of $1.96$, and the bands narrow as $n$ grows. The band in \eqref{eq:contrast-band} for $\Delta Q_{1,0}$, not shown in the table, has simultaneous coverage between $98.8\%$ and $99.2\%$, which agrees with its conservative construction.

\begin{table}[htbp]
    \centering
    \caption{Design 1. Simultaneous coverage, average width, and critical value of the $95\%$ uniform band of \textsc{DR}.}
    \label{tab:sim-band}
    \footnotesize
    \begin{tabular}{@{}lrrrcrrr@{}}
        \toprule
        & \multicolumn{3}{c}{$\bfa=0$} && \multicolumn{3}{c}{$\bfa=1$} \\
        \cmidrule(lr){2-4} \cmidrule(lr){6-8}
        $n$ & CP & Width & $\widehat c_{0.95}$ && CP & Width & $\widehat c_{0.95}$ \\
        \midrule
        500 & 93.4 & 0.402 & 2.577 && 93.0 & 0.332 & 2.583 \\
        1000 & 94.2 & 0.295 & 2.604 && 93.3 & 0.241 & 2.606 \\
        2000 & 93.8 & 0.206 & 2.628 && 93.2 & 0.170 & 2.626 \\
        \bottomrule
    \end{tabular}

    \vspace{1ex}
    
    \parbox{\textwidth}{\footnotesize \textit{Notes:} CP is the simultaneous coverage, in percent, of the $95\%$ band \eqref{eq:inversion-band} of \textsc{DR} over the 17 levels $\tau\in\{0.10,0.15,\ldots,0.90\}$ in 1000 replications. Width is the width of the band averaged over $\tau$ and over replications, and $\widehat c_{0.95}$ is the critical value averaged over replications. The largest Monte Carlo standard error of CP is 0.8.}
\end{table}

\section{Data application} \label{sec:application}

We apply the DR estimator in the PCI setting of Example \ref{ex:pci} to the Study to Understand Prognoses and Preferences for Outcomes and Risks of Treatments \citep[SUPPORT,][]{Connors1996}. The study evaluated the effects of right heart catheterization (RHC) in $n=5735$ critically ill patients admitted to the intensive care units of five medical centers. The treatment is $A = 1$ if RHC was performed within the first 24 hours of intensive care, which holds for 2184 patients, and $A=0$ otherwise. The recorded outcome is the survival time up to $30$ days, defined as the number of days from admission to death up to day $30$, where larger values represent better health outcomes. It is recorded in whole days. In total, 3843 patients ($67.0\%$) have the value 30. These data have been analyzed for the average treatment effect (ATE) of RHC under measured confounding \citep{tan2006jasa, tan2020jasa, tan2020Bka} and under proximal identification \citep{Cui2024, Tchetgen2024}. To our knowledge, QTEs of RHC on survival time up to 30 days have not been studied.

A distribution function with atoms violates Assumption \ref{asp:general-identification}(iv). We therefore follow the idea in \citet{machado2005quantiles} and add a jittering independent variable to the recorded outcome. Specifically, we add $V_1+V_2$, where $V_1$ is uniform on $[0,1)$ and $V_2$ is normal with mean zero and standard deviation $0.1$, and we call the result $Y$. The uniform part spreads a recorded value of $d$ days uniformly over $[d,d+1)$, and the small normal part smooths the density of $Y$ and keeps it positive. Because the added jittering variable is independent of all others, the CMR holds for $\bbone(Y\leq y)$ if it holds for the recorded outcome (\S\ref{S-subsec:supp-data-jitter} of the Supplementary Material). 
A quantile of $Y$ of at least 30 corresponds to a recorded survival time of 29 or 30 days. Among patients with and without RHC, $37.6\%$ and $30.2\%$ have a recorded survival time below 30 days.

We follow \citet{Cui2024} and \citet{Tchetgen2024} in the PCI setting. The treatment proxies are $\bfZ = $ (pafi1, paco21), the ratio of arterial oxygen tension to inspired oxygen fraction and the arterial carbon dioxide tension, respectively. The outcome proxies are $\bfW = $ (ph1, hema1), the arterial pH and the hematocrit. All four variables were measured on the first day. The covariates $\bfX$ are 67 baseline variables, covering demographics, vital signs, comorbidities, physiological status, the estimated probability of survival, and functional status. \S\ref{S-subsec:supp-data-vars} of the Supplementary Material lists details of all variables. \citet{Tchetgen2024} treat the four laboratory values as error-prone proxies of the underlying physiological state of a patient, which we also take as $U$, because it informs the decision to perform RHC and affects survival. The proxy conditions then require that the readings in $\bfZ$ affect survival only through this state, RHC and $\bfX$, and that the readings in $\bfW$ be unaffected by RHC and related to RHC and $\bfZ$ only through this state and $\bfX$. These conditions rest on clinical knowledge and cannot be tested. The data support the relevance of the proxies, as all partial correlations between $\bfZ$ and $\bfW$ given $(A,\bfX)$ are significant at the $0.05$ level \citep{Cui2024}. Thus, $\bfS = (\bfX, \bfW)$ and $\bfC = (A, \bfX, \bfZ)$. The implementation follows \S\ref{sec:simulation}, with the primary nuisance truncated at $\pm3$ and with weights on the standardized kernel inputs. The 50 binary covariates receive a quarter of the weight of the 17 continuous ones, so that the rare indicators do not dominate the kernel distances, and the proxies receive a larger weight, so that the 67 covariates do not dominate the proxies (\S\ref{S-subsec:supp-data-results}). 

We report the 10 levels $\tau\in\{0.050,0.075,\ldots,0.275\}$, at which the empirical quantile of $Y$ in each treatment group lies below 29.5 days, and the bands are taken over these levels.
We focus on these levels because, at higher levels, at least one counterfactual quantile lies near 30 days. There, the distribution of $Y$ is non-smooth at the scale of the bandwidth. 
The recorded value 30 holds for $67.0\%$ of the patients, and the added variable spreads it over about one day. In contrast, at most about $1\%$ of the patients in either group die on any single day from day 20 to day 29. The smoothed indicator $\Phi\{(y-Y_i)/u_n\}$ in \eqref{eq:dr-estimating} then yields a smoothed distribution function that differs from that of $Y$ by more than the sampling error. \S\ref{S-subsec:supp-data-smoothing} of the Supplementary Material compares, within each treatment group, the smoothed and the empirical quantiles on the grid $\{0.050,0.075,\ldots,0.400\}$. At every level at which the empirical quantile exceeds 29.5 days, the smoothed quantile lies 0.8 to 1.7 days below. At each considered level, however, the two differ by at most 0.17 days. \S\ref{S-subsec:supp-data-results} of the Supplementary Material compares DR
with PR, BR and CL, and repeats the analysis for 20 independent draws of the variable added to the outcome. 

\begin{table}[htbp]
    \centering
    \caption{RHC data analysis. Doubly robust estimates of the counterfactual quantiles of survival time up to 30 days, in days, and of their contrast.}
    \label{tab:data-dr}
    \footnotesize
    \begin{tabular}{@{}llrrrrr@{}}
        \toprule
        & & & \multicolumn{2}{c}{$95\%$ interval} & \multicolumn{2}{c}{$95\%$ band} \\
        \cmidrule(lr){4-5} \cmidrule(lr){6-7}
        Target & $\tau$ & Estimate & Lower & Upper & Lower & Upper \\
        \midrule
        $Q_{0}^\star(\tau)$ & 0.05 & 4.10 & 3.85 & 4.40 & 3.79 & 4.47 \\
         & 0.10 & 6.08 & 5.69 & 6.54 & 5.61 & 6.65 \\
         & 0.15 & 8.64 & 7.89 & 9.58 & 7.74 & 9.81 \\
         & 0.20 & 13.04 & 11.66 & 14.50 & 11.37 & 14.87 \\
         & 0.25 & 19.07 & 17.14 & 21.49 & 16.73 & 22.08 \\
        \midrule
        $Q_{1}^\star(\tau)$ & 0.05 & 3.60 & 3.32 & 3.93 & 3.27 & 4.02 \\
         & 0.10 & 5.21 & 4.77 & 5.73 & 4.68 & 5.87 \\
         & 0.15 & 7.24 & 6.61 & 7.97 & 6.47 & 8.16 \\
         & 0.20 & 9.34 & 8.44 & 10.56 & 8.25 & 10.93 \\
         & 0.25 & 13.37 & 11.58 & 15.53 & 11.19 & 16.15 \\
        \midrule
        $\Delta Q_{1,0}(\tau)$ & 0.05 & -0.50 & -1.14 & 0.15 & -1.27 & 0.30 \\
         & 0.10 & -0.87 & -1.90 & 0.18 & -2.08 & 0.37 \\
         & 0.15 & -1.40 & -3.19 & 0.28 & -3.53 & 0.59 \\
         & 0.20 & -3.70 & -6.33 & -0.78 & -6.90 & -0.11 \\
         & 0.25 & -5.69 & -10.33 & -1.18 & -11.37 & -0.08 \\
        \bottomrule
    \end{tabular}

    \vspace{1ex}
    
    \parbox{\textwidth}{\footnotesize \textit{Notes:} The outcome is $Y$ of \S\ref{sec:application}, the survival time plus the independent added variable $V_1+V_2$. The interval is \eqref{eq:inversion-interval} for $Q_{0}^\star$ and $Q_{1}^\star$. 
    The band is \eqref{eq:inversion-band} for $Q_{0}^\star$ and $Q_{1}^\star$ and \eqref{eq:contrast-band} for the contrast, over the 10 levels $\tau\in\{0.050,0.075,\ldots,0.275\}$. \S\ref{S-sec:supp-data-example} of the Supplementary Material reports the estimates at all 10 levels.}
\end{table}

\begin{figure}[ht]
    \centering
    \includegraphics[width=\textwidth]{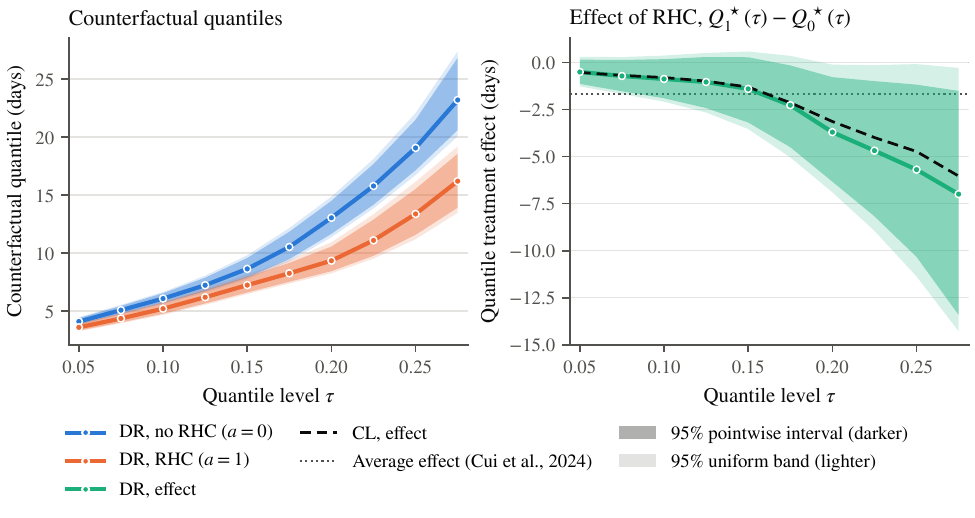}
    \caption{RHC and survival time up to 30 days. Left, \textsc{DR} estimates of the counterfactual quantiles without RHC ($a=0$) and with RHC ($a=1$), with $95\%$ pointwise intervals (darker shading) and $95\%$ uniform bands (lighter shading). Right, the \textsc{DR} estimate of the contrast $Q_1^\star(\tau)-Q_0^\star(\tau)$ with its $95\%$ pointwise interval (darker shading) and its $95\%$ band (lighter shading), the estimate of \textsc{CL} (dashed), and the proximal doubly robust ATE of $-1.66$ days reported by \citet{Cui2024} (dotted).}
    \label{fig:data}
\end{figure}

Table \ref{tab:data-dr} and the left panel of Figure \ref{fig:data} report the DR estimates. 
The estimated quantile of survival time with RHC [$\widehat Q_{1}^{\mathrm{dr}}(\tau)$] lies below that without RHC [$\widehat Q_{0}^{\mathrm{dr}}(\tau)$] at every level. For the contrast $\Delta Q_{1,0}(\tau)$, the point estimate is small at the lowest levels, $-0.50$ days at $\tau=0.05$, and grows in absolute value with $\tau$, to $-6.99$ days at $\tau=0.275$ (Table \ref{S-tab:supp-data-dr} of the Supplementary Material). The pointwise interval for the contrast contains zero for $\tau\leq0.150$ and lies below zero for $0.175\leq\tau\leq0.275$. The band for the contrast lies below zero for $0.200\leq\tau\leq0.275$, so the data suggest a harmful effect of RHC simultaneously over these levels. 

Figure \ref{fig:data} also shows the estimate of \textsc{CL}, which adjusts for the $67$ covariates but not for the proxies. From $\tau=0.075$ upward, the DR contrast lies below that of \textsc{CL}, with the two differing by $0.13$ to $0.96$ days at higher levels ($\tau \ge 0.175$). \citet{Cui2024} report the same pattern for the ATE of RHC ($-1.66$ days with the proxies versus $-1.17$ days with the standard estimator that ignores them; see also \citet{Tchetgen2024}), indicating that adjusting for unmeasured confounding via proxies reveals a more pronounced harmful effect of RHC. Our quantile analysis extends their findings by demonstrating that this additional effect is concentrated in the upper part of the examined survival distribution rather than being uniform across all levels. 

Thus, the quantile contrasts reveal meaningful distributional heterogeneity that a single average effect obscures. Because the ATE equals the integral of $\Delta Q_{1,0}(\tau)$ over $\tau\in(0,1)$, the proximal ATE of $-1.66$ days (marked by the dotted line in Figure~\ref{fig:data}) averages the contrast across all levels. While this average effect is moderate, the quantile contrast ranges from about half a day at the lowest levels to nearly seven days at $\tau=0.275$, before returning toward zero at higher levels where both counterfactual quantiles reach the $30$-day limit. These contrasts compare the marginal distributions of survival time with and without RHC. Of note, they do not identify which individual patients are harmed by RHC.

\section{Discussion} \label{sec:conclusion}

We developed doubly robust estimation and inference for counterfactual quantiles under unmeasured confounding, treating the NPIV and PCI settings as instances of one CMR without completeness. The bias of the score is bilinear in the two nuisance errors at an arbitrary anchor. The estimator is therefore consistent as long as the limiting dual nuisance solves the adjoint equation, regardless of the primary nuisance and the anchor. When the primary nuisance is correct, a misspecified dual nuisance biases the estimator only at second order. Three-way cross-fitting and kernel smoothing give a quantile process that converges at the $\sqrt n$ rate, with asymptotically exact intervals and bands for each counterfactual quantile and conservative ones for the contrasts.

Two extensions are natural. One is the setting of continuous doses, which require a smoothed target and slower rates. The other is a data-driven bandwidth that adapts to local changes of the outcome density.

\section*{Data availability statement}

The SUPPORT right heart catheterization data are publicly available from the datasets page of the Department of Biostatistics at Vanderbilt University.

\section*{Supplementary Materials}

The Supplementary Material contains remarks on the identification setup, primitive conditions for the assumptions in Example \ref{ex:npiv}, the derivation of the Riesz representer and the sign properties of the dual nuisance (\S\ref{S-sec:supp-identification-remarks}--\S\ref{S-sec:supp-dual}), the relation of the source condition to completeness, and efficiency in Example \ref{ex:pci} (\S\ref{S-sec:supp-cmr-content}), 
the minimax programs, the computation of the preliminary estimator, root selection and the nuisance rates (\S\ref{S-sec:supp-minimax}--\S\ref{S-sec:supp-rates}), the operator lemmas and all proofs (\S\ref{S-sec:supp-operator}--\S\ref{S-sec:supp-bootstrap}), the implementation, the double robustness tests and two further designs of the simulation study (\S\ref{S-sec:supp-simulations}), and the variables and additional results for the application (\S\ref{S-sec:supp-data-example}).

\bibliographystyle{jasa3}
\bibliography{DML_QTE}

\end{document}